\documentclass[conference]{IEEEtran}

\usepackage{cite}
\usepackage{amsmath,amssymb,amsfonts}
\usepackage{mismath}
\usepackage{algorithmic}
\usepackage{adjustbox}
\usepackage{graphicx}
\usepackage{textcomp}
\usepackage[table]{xcolor}
\usepackage{booktabs}
\usepackage{tabularx}
\usepackage{multirow}
\usepackage{xurl}
\usepackage{microtype}
\usepackage{placeins}
\usepackage{listings}
\lstdefinelanguage{Julia}{
  morekeywords={abstract,begin,break,const,continue,do,else,elseif,end,export,
    false,for,function,global,if,import,in,let,local,macro,module,mutable,
    quote,return,struct,true,try,catch,finally,using,where,while},
  sensitive=true,
  morecomment=[l]\#,
  morestring=[b]",
}
\makeatletter
\lst@AddToHook{TextStyle}{\let\lst@postbreak\@empty}
\makeatother

\usepackage[colorinlistoftodos,prependcaption,textsize=normalsize]{todonotes}
\presetkeys%
    {todonotes}%
    {backgroundcolor=yellow}{}
    
\def\BibTeX{{\rm B\kern-.05em{\sc i\kern-.025em b}\kern-.08em
    T\kern-.1667em\lower.7ex\hbox{E}\kern-.125emX}}

\newif\ifblindreview

\blindreviewfalse

\makeatletter
\newcommand{\linebreakand}{%
  \end{@IEEEauthorhalign}
  \hfill\mbox{}\par
  \mbox{}\hfill\begin{@IEEEauthorhalign}
}
\newsavebox{\@blindbox}
\newcommand{\blindauthor}[2]{%
  \ifblindreview
    \author{%
      \end{@IEEEauthorhalign}%
      \setbox\@blindbox=\vbox{\hsize=\textwidth\centering
        \mbox{}\hfill\begin{@IEEEauthorhalign}#2\end{@IEEEauthorhalign}\hfill\mbox{}\par}%
      \vbox to \dimexpr\ht\@blindbox+\dp\@blindbox\relax{%
        \hsize=\textwidth\vfill
        \centering{\@IEEEauthorblockNstyle #1\par}%
        \vfill}%
      \begin{@IEEEauthorhalign}%
    }%
  \else
    \author{#2}%
  \fi
}
\newcommand{\blindredact}[2]{%
  \ifblindreview
    \setbox\@blindbox=\vbox{\hsize=\columnwidth #2\par}%
    \vbox to \dimexpr\ht\@blindbox+\dp\@blindbox\relax{%
      \hsize=\columnwidth
      #1\par
      \vfill}%
  \else
    #2%
  \fi
}
\makeatother

\begin{document}

\title{TAU-Guided Performance Engineering of Julia DMRG: GPU Performance Parity on NVIDIA and AMD, with Distributed-Memory MPI Improvements}

\blindauthor{Authors omitted for review.}{\IEEEauthorblockN{Nicholas Chaimov}
\IEEEauthorblockA{%
\textit{ParaTools, Inc.}\\
Portland, OR, USA \\
0000-0001-7807-7620}
\and
\IEEEauthorblockN{Matthew Blomquist}
\IEEEauthorblockA{
\textit{Lawrence Berkeley National Laboratory}\\
Berkeley, CA, USA \\
0000-0002-0639-7251}
\and
\IEEEauthorblockN{Gregor Dai\ss{}}
\IEEEauthorblockA{
\textit{Los Alamos National Laboratory}\\
Los Alamos, NM, USA \\
0000-0002-0989-5985}
\linebreakand
\IEEEauthorblockN{Philip Fackler}
\IEEEauthorblockA{
\textit{Oak Ridge National Laboratory}\\
Oak Ridge, TN, USA \\
0000-0003-4837-6181}
\and
\IEEEauthorblockN{Elijah Pelofske}
\IEEEauthorblockA{ 
\textit{Los Alamos National Laboratory}\\
Los Alamos, NM, USA \\
0000-0003-2673-796X}
\and
\IEEEauthorblockN{Patrick Diehl}
\IEEEauthorblockA{
\textit{Los Alamos National Laboratory}\\
Los Alamos, NM, USA \\
0000-0003-3922-8419}
\linebreakand
\IEEEauthorblockN{Ermal Rrapaj}
\IEEEauthorblockA{\textit{Lawrence Berkeley National Laboratory} \\
Berkeley, CA, USA \\
0000-0002-3222-7010}
\and
\IEEEauthorblockN{Sameer Shende}
\IEEEauthorblockA{%
\textit{ParaTools, Inc.}\\
Eugene, OR, USA \\
0000-0002-2592-669X}
}

\maketitle

\begin{abstract}
Julia offers a productive environment for high-performance scientific
computing, but its just-in-time (JIT) compilation, dynamic dispatch, task
runtime, and GPU programming models complicate whole-application
performance analysis. We extend the TAU Performance System to support
Julia applications through manual and automatic instrumentation,
JIT-aware sampling, GPU activity measurement, BLAS interception, and
garbage-collection monitoring. We apply these capabilities to a Julia
implementation of the density matrix renormalization group (DMRG)
method, based on \texttt{ITensors.jl}, for computing Heisenberg-model
ground states. Our study considers
two complementary execution modes: single-node GPU runs on NVIDIA and
AMD systems, and distributed-memory CPU runs using MPI. For the GPU
case, TAU identifies substantial platform-dependent costs associated
with tensor indexing, memory allocation, synchronization, and dense
linear algebra. These measurements expose the sources of observed
performance differences between CUDA and ROCm executions and guide
targeted changes that address the identified bottlenecks. For
distributed-memory runs, TAU provides a unified view of computation and
communication behavior across MPI ranks. The resulting workflow
demonstrates how language-aware performance measurement can support
performance engineering and portability of Julia-based tensor-network
applications across heterogeneous HPC systems. Using this workflow, we
brought the ROCm implementation to performance parity with or better
than CUDA.
\end{abstract}


\section{Introduction}
\label{sec:intro}

When evaluating a distributed
implementation of the density matrix renormalization group (DMRG) method~\cite{blomquist2026subspaceenrichmentdistributedmemoryrealspace} built with
\texttt{ITensors.jl}~\cite{itensor,itensor-r0.3}, we observed substantial and
initially unexplained performance differences between the NVIDIA and AMD GPU
backends. Application-level timing alone could not identify their causes.
We used this application as a representative
real-world workload to identify bottlenecks across the Julia, GPU-runtime, and
communication layers. The resulting analysis guided fixes that improved the
performance and observability of the application stack.

For unified observability across this stack, we
extended the TAU Performance System~\cite{Shende2006,tau-exascale} with native
support for Julia~\cite{bezanson_julia_2017}. TAU allows users to combine multiple monitoring techniques
within one execution: manual and macro-based instrumentation through
\texttt{TAUProfile.jl} alongside automatic capture of existing
\texttt{TimerOutputs.jl}~\cite{timeroutputsjl} regions; JIT-aware event-based sampling; automatic
instrumentation via LLVM IR rewriting covering both statically and dynamically
dispatched methods; GPU activity measurement through NVIDIA CUPTI~\cite{nvidia_cupti} and AMD
ROCprofiler-SDK~\cite{amd_rocprofiler_sdk}; BLAS interception through \texttt{libblastrampoline}~\cite{libblastrampoline}; and
garbage-collection monitoring via Julia's garbage collector extension callbacks. These
measurements are synthesized into a single TAU profile or Perfetto~\cite{perfetto} trace.

We present the architecture and trade-offs of TAU's Julia measurement
capabilities and show how selective instrumentation, JIT-aware
sampling, runtime hooks, and focused tracing work together. We apply these
capabilities to the DMRG application described above across
multiple platforms: single-node GPU runs on NVIDIA A100, AMD Instinct MI210,
and AMD Instinct MI300A nodes, and a multi-node CPU
implementation on AMD EPYC 7763 CPUs using MPI across 1 to 16 nodes of
Perlmutter at the National Energy Research Scientific Computing Center (NERSC)~\cite{nersc_perlmutter}.

The contributions of this work are as follows:
\begin{itemize}
    \item We extend TAU with Julia-aware measurement capabilities,
    including manual and automatic instrumentation, JIT-aware sampling, GPU
    activity measurement, BLAS interception, and garbage-collection monitoring.
    \item We use TAU to diagnose performance-portability bottlenecks in a
    GPU \texttt{ITensors.jl} DMRG application across CUDA and ROCm,
    identifying inefficient dense linear algebra and device
    memory-management behavior that guide targeted optimizations.
    \item We apply TAU to distributed-memory MPI executions on NERSC
    Perlmutter, identifying unnecessary tensor-storage copies and repeated
    intermediate allocations. Our optimizations reduce later DMRG sweep times
    on eight nodes by 37\,\% ($1.59\mul$ speedup).
\end{itemize}

The paper is organized as follows. Section~\ref{sec:related} reviews related work, and Section~\ref{sec:application} introduces the DMRG method. Section~\ref{sec:tau-julia} describes TAU's Julia integration. Section~\ref{sec:gpu-results} presents the GPU performance improvements identified in this study, while Section~\ref{sec:mpi-results} examines the MPI bottlenecks revealed by TAU. Finally, Section~\ref{sec:conclusion} concludes the paper.


\section{Related Work}
\label{sec:related}
Performance analysis tools such as TAU~\cite{Shende2006,tau-exascale},
Score-P~\cite{score-p}, and HPCToolkit~\cite{hpctoolkit} support profiling and
tracing of HPC applications across CPUs, MPI, threads, and accelerators.
However, Julia complicates conventional measurement because methods are
specialized and compiled just in time, dynamic dispatch can create new
specializations during execution~\cite{pelenitsyn2021typestability}, and performance-relevant activity spans
Julia code, its runtime, GPU libraries, and MPI.

Julia provides built-in sampling through \texttt{Profile}~\cite{julia-profile},
and \texttt{CUDA.jl} provides integrated GPU profiling and interfaces to NVIDIA
tools~\cite{cuda-jl-profiling}. Our TAU Julia support combines
language-aware instrumentation and sampling with TAU's
existing support for MPI and vendor GPU profiling interfaces, providing a
unified stack-wide view. Prior studies have evaluated Julia for HPC workloads~\cite{churavy2022bridging,candelaresi2026trixiscaling}, cross-vendor GPU portability~\cite{lin2021portability,godoy2023portability,godoy2023frontier,willemsen2026autotuning}, and MPI scaling~\cite{hunold2020communication,rizvi2021communication,bishnu2023mpasocean}.

Several packages have been built which provide Julia bindings for performance tools. \texttt{ScoreP.jl}~\cite{scorep-julia} wraps the user region interface of Score-P~\cite{score-p}, such that regions annotated with a macro are recorded in Score-P profiles, providing similar functionality to the manual interface in \texttt{TAUProfile.jl} described here. Similarly, \texttt{Extrae.jl}~\cite{sanchez2025extrae} provides Julia bindings for the Extrae tracing library~\cite{extrae}; it maps Julia threads and \texttt{Distributed.jl}~\cite{julia_distributed} workers onto Extrae's resource model, records MPI calls by preloading Extrae's MPI interposition library through \texttt{MPI.jl}~\cite{byrne_mpijl}, and provides a \texttt{@user\_function} macro for marking Julia functions. \texttt{LIKWID.jl}~\cite{likwidjl,rohl2023likwid5}, \texttt{PAPI.jl}~\cite{papijl,terpstra2010collecting}, and \texttt{LinuxPerf.jl}~\cite{linuxperfjl} read hardware performance counters around a marked region or function call, while \texttt{NVTX.jl}~\cite{nvtxjl}, \texttt{IntelITT.jl}~\cite{intelittjl,ittnotify}, and \texttt{Tracy.jl}~\cite{tracyjl} expose manual annotation APIs. The key difference between these and the TAU instrumentor we describe is the ability to instrument both statically and dynamically dispatched functions by annotation of a single entry point.

Prior work has addressed distributed-memory DMRG through parallel tensor
contractions~\cite{levy2020distributed}. Here, we use an \texttt{ITensors.jl}-based DMRG application~\cite{itensor,itensor-r0.3} as a realistic case study. We demonstrate how TAU
identifies GPU performance-portability and distributed-memory allocation
bottlenecks and guides targeted optimizations.


\section{Density Matrix Renormalization Group}
\label{sec:application}

DMRG (Density Matrix Renormalization Group)~\cite{White:1992, White:1993} is a tensor-network-based computational physics algorithm which is useful for a wide variety of physics simulations ranging from approximating coherent quantum dynamics to quantum Hamiltonian ground-state preparation~\cite{PRXQuantum.5.040339}. DMRG is one of the few available classes of computational techniques that can reliably simulate low-temperature quantum physics, making it a powerful tool for condensed matter physics~\cite{Shibata_1997}, quantum computation benchmarking~\cite{PRXQuantum.4.020304, Waintal_2026}, and quantum information sciences in general. Making use of accelerated numerical linear algebra computation on GPUs, and creating distributed DMRG codes that are compatible with large-scale HPC clusters, greatly expands the type of numerical computational physics studies that can be performed. Here, we consider the task of using the distributed and GPU-based real-space parallel DMRG implementation~\cite{blomquist2026subspaceenrichmentdistributedmemoryrealspace} (built upon \texttt{ITensors.jl}~\cite{itensor, itensor-r0.3}) to approximately prepare the ground state of a prototypical quantum Hamiltonian (measured in the form of the ground-state energy, equivalently the minimum eigenvalue): a 2D square $12 \times 12$-site isotropic antiferromagnetic Heisenberg model with open boundaries defined in Pauli form as

\begin{equation}
    \mathcal{H} = \frac{1}{4} \sum_{ \langle i,j \rangle } X_i X_j + Y_i Y_j + Z_i Z_j. 
    \label{eq:2d_lattice}
\end{equation}

This model is a test case of a reasonably challenging quantum Hamiltonian to find the ground state of, in particular because of the high entanglement required to accurately simulate the model, as it is 2D (DMRG works very well for 1D systems). Heisenberg quantum Hamiltonians are of interest for low-temperature physics because they can be good models of low-temperature quantum magnets~\cite{PhysRevLett.72.1096, PhysRevLett.86.3144}. Moreover, the computational capability of obtaining ground-state eigenvectors or eigenvalues of strongly correlated low-temperature quantum systems is relevant for a variety of physical sciences, in particular computational physics, and is also extremely computationally challenging in general~\cite{Schuch_2008, kempe2006complexity, Zheng_2017}, thus necessitating both HPC and careful software design.


\section{Monitoring Julia Applications with TAU}
\label{sec:tau-julia}

\subsection{The TAU Performance System}

The TAU Performance System~\cite{Shende2006,tau-exascale} is a portable profiling and tracing toolkit for parallel programs written in Fortran, C, C++, Python, and other languages.
TAU records events registered through its measurement API: \emph{interval} events, such as a timer started at a function's entry and stopped at its exit, and \emph{atomic} events, such as the size of an MPI message, which carry a value at a single point in time. TAU also intercepts calls to libraries such as MPI and POSIX I/O through wrapper libraries that can be preloaded at run time, registers callbacks with the tool interfaces of programming models and runtimes including OpenMP, OpenACC, Kokkos, and the CUDA, HIP, and SYCL GPU runtimes, and supports event-based sampling, which periodically interrupts the program and unwinds its call stack without any modification to the application~\cite{tau-exascale}.


\subsection{Extending TAU with Julia Support}
Because Julia libraries are typically written in Julia itself rather than in compiled C or Fortran extensions, TAU must instrument Julia's runtime and JIT compiler directly rather than relying on ahead-of-time source or compiler instrumentation~\cite{pdt}. Julia compiles methods just in time through LLVM~\cite{julia_llvm}, producing a separate specialization of each method for each combination of concrete argument types with which it is called. Calls whose argument types cannot be inferred at compile time are resolved by dynamic dispatch and compiled only when first reached; instrumentation must therefore be applied while the program executes. Julia also expresses a far wider range of operations as method calls than conventional compiled languages do, down to individual arithmetic operations, such that naively instrumenting every method would incur prohibitively high overhead. Further challenges arise from Julia's runtime: the same Julia source may be compiled both for the host and, through \texttt{GPUCompiler.jl}~\cite{besard2019juliagpu}, for a GPU, where calls into TAU's host-side measurement library cannot execute, and Julia's exceptions unwind via \texttt{setjmp}/\texttt{longjmp}, which can break the strict nesting of timers required by TAU.

\subsection{Manual and Macro-Based Instrumentation}
The foundation of TAU's Julia support is \texttt{TAUProfile.jl}, a Julia package that wraps TAU's C-language instrumentation API. Applications are launched through \texttt{tau\_julia}, a wrapper script that replaces the \texttt{julia} command, adds \texttt{TAUProfile.jl} to Julia's load path, and configures the environment such that the package can locate the desired TAU shared library. The package uses Julia's \texttt{ccall} mechanism~\cite{julia_c_interface} to call TAU's C API from Julia. The simplest interface exposes \texttt{tau\_start} and \texttt{tau\_stop}, which start and stop a TAU timer identified by name. On top of this base, macros provide instrumentation in an idiomatic style. \texttt{@tau} wraps an arbitrary expression in a TAU timer inside a \texttt{try}/\texttt{finally} block, so that the timer is stopped even if the expression throws an exception. \texttt{@tau\_func} wraps a function definition and derives the timer name from the function name.

\paragraph{\texttt{TimerOutputs.jl}} Julia applications may measure their own performance with \texttt{TimerOutputs.jl}~\cite{timeroutputsjl}, which provides a \texttt{@timeit} macro to time labeled sections of code and accumulate the results in a \texttt{TimerOutput} object. TAU includes a wrapper which can create TAU timers corresponding to these regions, so that an application already instrumented with \texttt{TimerOutputs.jl} can be directly used with TAU with no changes to its source. To implement this, TAU loads a small module before the application starts which intercepts the loading of modules and replaces \texttt{TimerOutputs.jl}'s \texttt{push!(to, label)} and \texttt{pop!(to)} methods. The replacement methods start or stop a corresponding TAU timer named after the section label.

\subsection{Event-Based Sampling of Julia Code}

For ahead-of-time compiled code, including native code, Julia's system image, and precompiled package images, TAU resolves sampled addresses through the symbol table or DWARF debug information of the file containing the code. Code compiled by Julia's JIT, however, resides in anonymous memory mappings. TAU resolves samples in JIT-compiled code by querying Julia's own symbolizer, \texttt{jl\_getFunctionInfo}~\cite{julia_external_profile}. The Julia runtime provides the full inlining chain for the address. TAU attributes each sample to the outermost frame. 

\subsection{Automatic Instrumentation by Julia IR Rewriting}

\begin{figure}[tb]
  \centering
  \centerline{\includegraphics[width=\columnwidth]{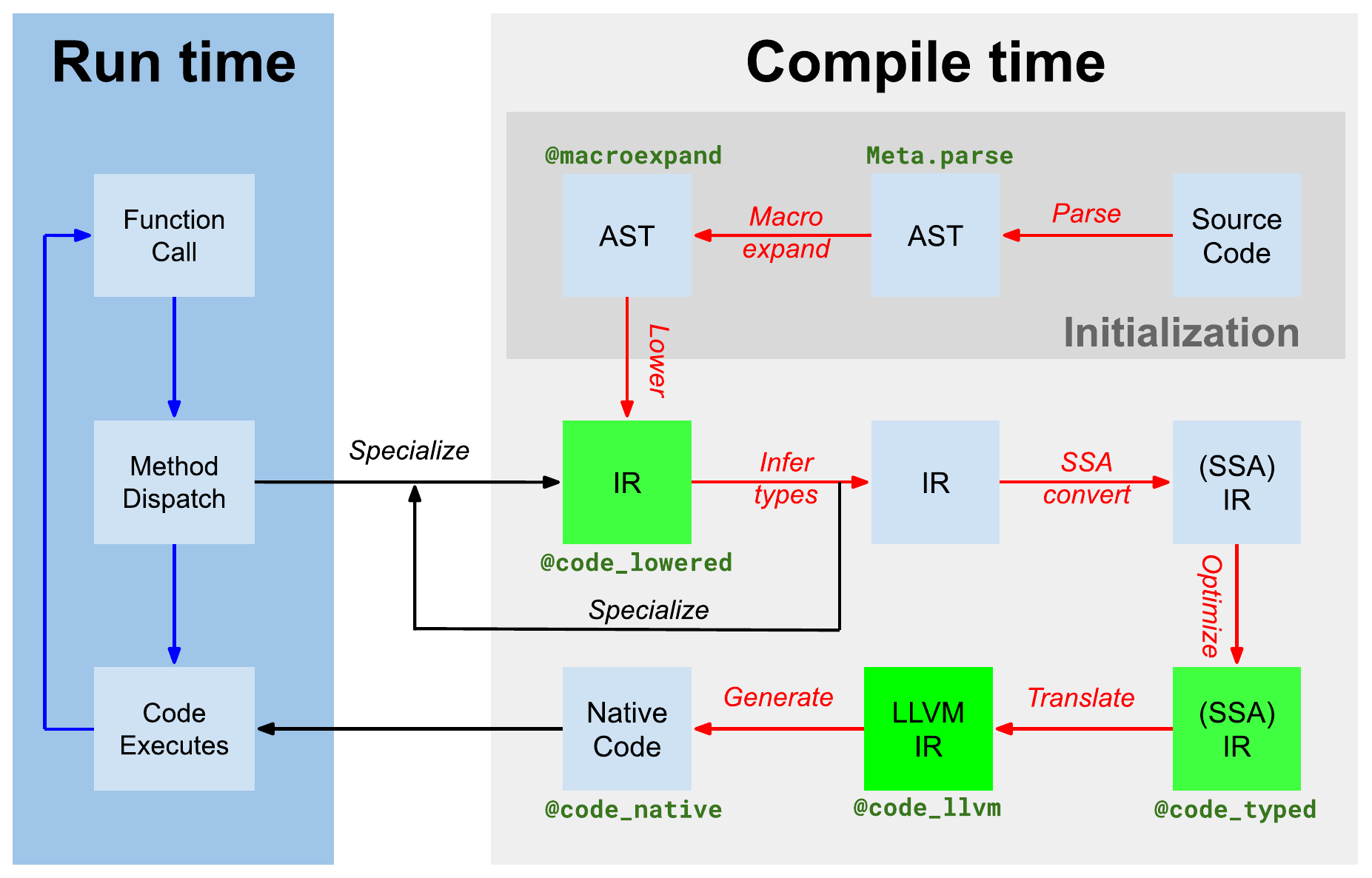}}
  \caption{Code generation stages of the Julia compiler and runtime. Points where TAU instrumentation can be added are shown in green.}
  \label{fig:julia-stages}
\end{figure}

Manual instrumentation requires the user to decide in advance which regions to measure. The ideal automatic instrumentation technique would instead capture application and library functions through a \texttt{tau\_julia} wrapper with functionality similar to the \texttt{tau\_python} wrapper TAU provides for Python. Julia exposes many stages of compilation from within the language. Functions are first parsed to an abstract syntax tree, then lowered to an untyped intermediate representation upon which type inference is performed to yield a typed intermediate representation, which is lowered to LLVM IR and finally to machine code. Figure~\ref{fig:julia-stages} shows the code generation flow and identifies the points where TAU instrumentation could be added.

Given a function, TAU's Julia IR rewriter transforms its IR to start a timer at function entry and stop it at every return, wraps the whole function body in a try/catch block so that the timer is also stopped if the function exits by an unhandled exception, and recurses into every callee, applying the same instrumentation to each, so that the entire call tree is wrapped in TAU timers. The rewriter is exposed through a macro, \texttt{@tau\_rewrite}, which is applied to a single entry-point invocation, such as that of the function an application designates with Julia's \texttt{@main} macro, so that instrumenting an application requires only the addition of the macro to the call to an entry-point function.

The IR rewriter uses Julia's \texttt{AbstractInterpreter} interface to hook into Julia's type inference engine through a custom \texttt{TracingInterpreter}. It combines two complementary approaches: methods whose concrete types can be deduced statically are instrumented and compiled ahead of time by rewriting their typed SSA \texttt{CodeInfo}; all other methods are instrumented by rewriting their untyped \texttt{IRCode}, so that every specialization that Julia later generates for them will carry the instrumentation. Instrumented specializations are stored in Julia's global code cache, which allows the rewriter to trace both statically and dynamically dispatched functions.

\subsection{Automatic Instrumentation by LLVM IR Rewriting}
The \texttt{AbstractInterpreter}-based rewriter has two limitations that follow from inserting instrumentation into Julia's IR instead of at a later stage of code generation. The inserted try/catch blocks are visible to Julia's optimizer and can inhibit optimizations such as vectorization and bounds-check elimination in the instrumented code. Instrumented specializations are stored in Julia's global code cache, which is also consulted when compiling GPU code, such that code inlined into kernel code could incorporate the instrumented version of a method earlier instrumented for use on the host. Because neither calls into TAU nor Julia's exception handling mechanism required by the try/catch block can be compiled for the GPU, it is not possible to instrument any function which could be used in GPU code.

Both limitations are avoided if TAU instrumentation is instead inserted into LLVM IR, after Julia has already produced Julia IR. To accomplish this, we need to insert an LLVM pass plugin into the pipeline used internally by Julia. While Julia accepts arbitrary LLVM options, its JIT constructs a fresh LLVM pass pipeline that does not run plugins specified this way. To allow compilation with a custom LLVM pass, we use \texttt{GPUCompiler.jl}~\cite{besard2019juliagpu}, which in addition to its GPU targets provides a native target that replicates the behavior of the standard Julia compiler. Through \texttt{GPUCompiler.jl}, we drive a separate compilation pipeline from within Julia and instrument the resulting LLVM IR. We use the LLVM plugin instrumentation method in all experiments in this paper.

\paragraph{Instrumentation pass} The instrumentation pass is implemented using \texttt{LLVM.jl}~\cite{llvmjl} and runs inside a \texttt{GPUCompiler.jl} compilation job. For each Julia function in an LLVM module, the pass inserts a call to \texttt{Tau\_start} at function entry and a call to \texttt{Tau\_stop} before every return, wraps the function body in an exception handler which calls \texttt{Tau\_stop} on abnormal return through an exception, and sets the running task's \emph{sticky} flag immediately before the entry hook to pin the task to its current thread while its timer is open.

\paragraph{Instrumentation via the static call graph} When the entry function is invoked through \texttt{@tau\_rewrite}, the instrumentor constructs a \texttt{GPUCompiler.jl} job for it using the native target. Type inference for this job runs in \texttt{GPUCompiler.jl}'s own interpreter against its code cache and collects every \texttt{CodeInstance} reachable from the entry point. The selected methods are emitted together into a single LLVM module, with the instrumentation pass described above running from \texttt{GPUCompiler.jl}'s \texttt{finish\_module!} callback. The optimized module is then added to Julia's JIT cache. Methods excluded by the user are declared in the module but LLVM IR is not emitted so that they resolve at link time to the version compiled by Julia's standard compilation pipeline.

\paragraph{Runtime-dispatched specializations} Dynamically dispatched code is compiled only when a call is dispatched at run time and is therefore invisible to the static instrumentor. To allow for instrumentation of dynamically dispatched functions, the instrumentor replaces Julia's type inference entry point using \texttt{jl\_set\_typeinf\_func}. For each new method specialization that is selected for instrumentation, the replacement runs Julia's standard \texttt{NativeInterpreter}, emits the resulting \texttt{CodeInstance} as a single-function LLVM module with \texttt{jl\_emit\_native}, applies the same instrumentation pass, compiles the module with the JIT, and replaces the \texttt{CodeInstance}'s function pointer with that of the instrumented version, so that subsequent dynamic dispatches reach the instrumented code.

\paragraph{Avoiding overhead} The LLVM-level instrumentor inserts its hooks after Julia-level inference and inlining have completed, when \texttt{jl\_emit\_native} has already produced LLVM IR, but before LLVM optimization. Because the inlining that eliminates small methods takes place in Julia's optimizer before LLVM IR is emitted, only methods that are retained after Julia's inlining pass, and that would therefore appear on the call stack of the uninstrumented program, are instrumented, and LLVM still optimizes each instrumented body afterwards. Table~\ref{tab:overhead} shows the overhead for the configurations of TAU used in the experiments described in this paper.

  \begin{table}[htb]
	\centering
	\caption{TAU overhead (\% time increase) for DMRG sweeps 2--17.}
	\label{tab:overhead}
	\footnotesize
	\setlength{\tabcolsep}{4pt}
	\begin{tabular}{@{}lr@{}}
	  \toprule
	  Measurement & Overhead \\
	  \midrule
	  Garbage collection monitoring             & $1.3\% \pm 1.7\%$ \\
	  Sampling (50\,ms period)                  & $1.2\% \pm 0.7\%$ \\
	  LLVM instrumentation (selected functions) & $4.9\% \pm 3.7\%$ \\
	  CUPTI, kernel and copy activity           & $23.3\% \pm 2.0\%$ \\
	  \bottomrule
	\end{tabular}
  \end{table}

\subsection{GPU Profiling}
Julia programs use NVIDIA GPUs through \texttt{CUDA.jl}~\cite{besard2019juliagpu}, which compiles Julia kernels with \texttt{GPUCompiler.jl} and uses the CUDA driver and runtime libraries to launch them and to manage device memory and transfers. TAU supports CUDA through CUPTI~\cite{nvidia_cupti}, NVIDIA's profiling interface, through which CUDA delivers callbacks for driver and runtime API calls and records the execution of kernels and memory transfers on the device. Because these callbacks are delivered by CUDA itself, they are language-agnostic. Kernel profiling through CUPTI can be combined with any of the host-side instrumentation methods described above, so that time spent in Julia code on the host can be related to the kernels it launches.

Julia programs use AMD GPUs through \texttt{AMDGPU.jl}~\cite{amdgpujl}, which, like \texttt{CUDA.jl}, compiles Julia kernels with \texttt{GPUCompiler.jl}, but loads and launches them through AMD's HIP runtime. TAU profiles these programs with ROCprofiler-SDK~\cite{amd_rocprofiler_sdk}, the profiling interface of AMD's ROCm platform. Through ROCprofiler-SDK, TAU receives callbacks for HIP runtime and HSA API calls, device memory allocations, ROCTx markers and RCCL collectives, and for the completion of kernel dispatch. Kernel profiling through ROCprofiler-SDK can be combined with host-side Julia instrumentation just as with CUPTI.

\subsection{BLAS Instrumentation}
Julia's \texttt{LinearAlgebra} standard library does not link against a BLAS implementation directly. It instead calls \texttt{libblastrampoline}~\cite{libblastrampoline}, which exports the standard BLAS and LAPACK symbols and forwards each call through a table of function pointers to a backend selected at run time. Because BLAS worker threads launched through this mechanism are not Julia-level threads, they are not instrumented by TAU. TAU instead wraps \texttt{libblastrampoline} and rewrites its forwarding table to call TAU-instrumented wrappers.


\section{GPU Performance Analysis and Optimizations}
\label{sec:gpu-results}
We began our analysis on a single-node, FP64 GPU version of the code. Here, we use the Heisenberg model \eqref{eq:2d_lattice} with a $20 \times 20$ lattice and cap our bond dimension, $\chi=400$, to fit within GPU memory. Our analysis used three GPU nodes available \ifblindreview on a local GPU cluster\else at the University of Oregon Frank cluster\fi: Saturn, equipped with an NVIDIA A100 GPU; Gilgamesh, equipped with an AMD MI210 GPU; and Odyssey, equipped with an AMD MI300A APU (Table~\ref{tab:systems}). 

\begin{table}[ht]
  \centering
  \caption{System configurations for single-node GPU evaluation.}
  \label{tab:systems}
  \footnotesize
  \setlength{\tabcolsep}{4pt}
  \begin{tabular}{@{}llll@{}}
    \toprule
                & \texttt{saturn}    & \texttt{gilgamesh} & \texttt{odyssey} \\
    \midrule
    GPU         & NVIDIA A100        & AMD MI210          & AMD MI300A \\
    GPUs        & 3                  & 2                  & 4 \\
    GPU memory  & 80\,GB             & 64\,GB             & 94\,GiB \\
    GPU runtime & CUDA 12.8          & ROCm 7.1.1         & ROCm 7.2.4 \\
    CPU         & Xeon 8367HC        & EPYC 7413          & MI300A \\
    CPU cores   & $4 \times 26$      & $2 \times 24$      & $4 \times 24$ \\
    Host memory & 384\,GB            & 512\,GB            & 512\,GB \\
    OS          & Ubuntu 22.04       & RHEL 8.7           & RHEL 8.10 \\
    \bottomrule
  \end{tabular}
\end{table}

\begin{figure}[htb]
  \centering
  \centerline{\includegraphics[width=\columnwidth]{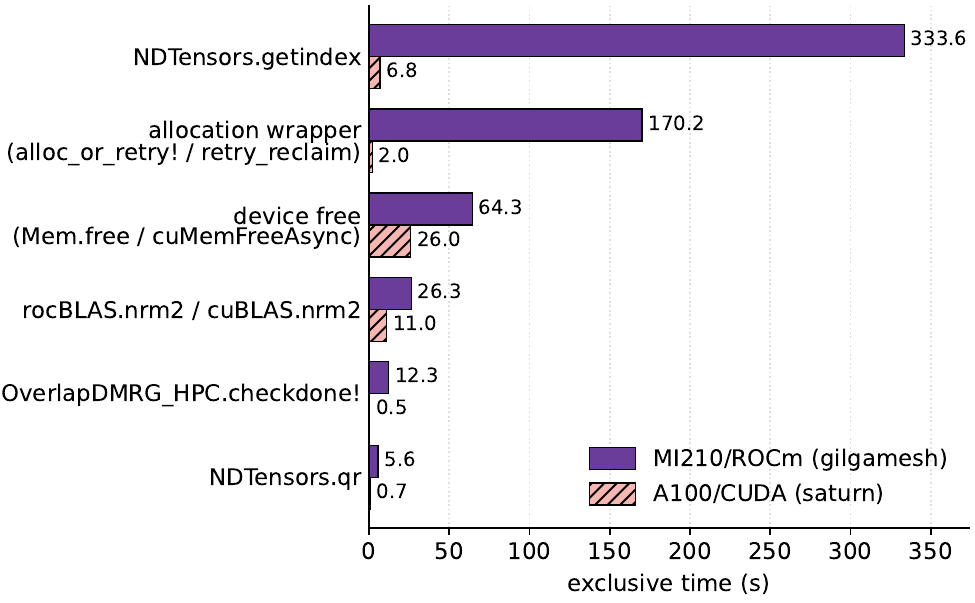}}
  \caption{Instrumented exclusive time collected by TAU of same or equivalent functions that differed between CUDA and ROCm.}
  \label{fig:exp1_gilgamesh_vs_saturn_timers}
\end{figure}

Our baseline measurements showed that the sum of sweep times for 17 sweeps on the $20 \times 20$ lattice with $\chi \le 400$ on a single A100 was 239.6\,s, while on a single MI210 running the same configuration the time was 726.8\,s for a ratio of $3.03\mul$. This difference runs in the opposite direction to the FP64 performance of the GPUs in question, with the MI210 offering $2.3\mul$ the FP64 throughput of the A100 on both vector and tensor cores. Our first measurement was to use TAU's LLVM plugin to instrument relevant Julia modules, including the application itself, \texttt{NDTensors.jl}, \texttt{CUDA.jl}, \texttt{AMDGPU.jl}, and Julia standard library functions, excluding frequently called, short-running functions such as arithmetic primitives. Figure~\ref{fig:exp1_gilgamesh_vs_saturn_timers} shows functions, or pairs of equivalent functions where the exact identity differed, whose exclusive times differed meaningfully between the two systems.

For timers present on both systems, the most striking difference is that the Gilgamesh/ROCm run spends far more time in \texttt{NDTensors.getindex}---nearly $50\mul$ more than on Saturn. ROCm also spends much more time in memory allocation (\texttt{alloc\_or\_retry!}) than on CUDA (\texttt{retry\_reclaim}).

\begin{figure}[htb]
  \centering
  \centerline{\includegraphics[width=\columnwidth]{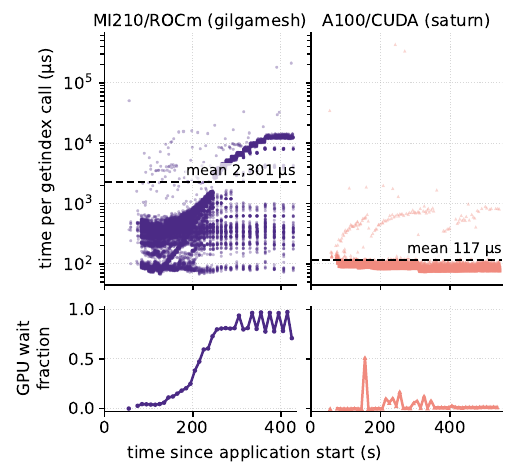}}
  \caption{Instrumented trace of \texttt{NDTensors.getindex} call time (top) and fraction spent waiting on GPU synchronization (bottom). At later sweeps, GPU wait time increases towards 100\,\% for ROCm but not for CUDA.}
  \label{fig:exp3_getindex_qbusy_gilgamesh_vs_saturn}
\end{figure}

Collecting a callpath profile showed that nearly all time in \texttt{NDTensors.getindex} was attributable to the line \lstinline[language=Julia]{inner(y, x) = (dag(y) * x)[]} in \texttt{ITensors.jl}. We then collected Perfetto traces of \texttt{NDTensors.getindex} including simultaneous GPU metrics for each call. As shown in Figure~\ref{fig:exp3_getindex_qbusy_gilgamesh_vs_saturn}, the growth in time per \texttt{getindex} call correlated with growth in the fraction of time that was spent waiting on GPU synchronization on ROCm, while this did not occur on CUDA. Thus, the rising time spent in \texttt{getindex} is a downstream effect of increased time spent waiting on kernel completion.

\begin{figure}[htb]
  \centering
  \centerline{\includegraphics[width=\columnwidth]{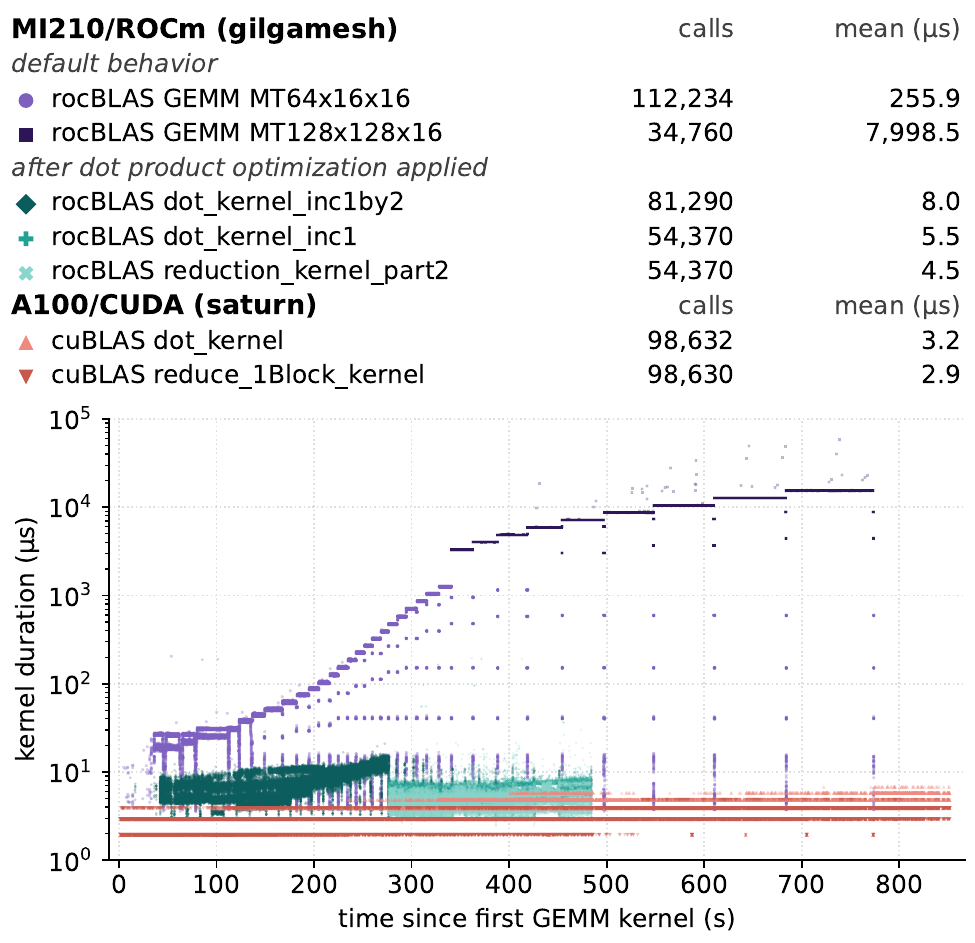}}
  \caption{Instrumented trace of inner product kernels on CUDA (red), ROCm before optimization (purple), and ROCm after optimization (green).}
  \label{fig:exp4_innerprod_kernels_gilgamesh_vs_saturn}
\end{figure}

To understand this, we used TAU to collect Perfetto traces for kernels dispatched during execution of the line \lstinline[language=Julia]{inner(y, x) = (dag(y) * x)[]}. Figure~\ref{fig:exp4_innerprod_kernels_gilgamesh_vs_saturn} shows a trace of time spent in each kernel for the MI210 (purple) and the A100 (red). The same stairstep pattern of increasing time per call over successive sweeps as was seen for \texttt{getindex} is seen here, showing that the behavior of \texttt{getindex} stemmed from different behavior of the underlying kernels rather than anything on the host side.


The legend of Figure~\ref{fig:exp4_innerprod_kernels_gilgamesh_vs_saturn} shows the names of the kernels, which reveal the reason for the difference in behavior. The code in question carried out a $1\mul1\mul k$ \texttt{DGEMM}. The underlying cuBLAS library applied an optimization to transform this into a dot product followed by a reduction, while rocBLAS did not apply such an optimization. Thus, work being performed in the kernel was serialized, with the increased time in each kernel invocation representing increased $k$ across sweeps. 
 
To correct this issue, we implemented the missing optimization as a specialization of \texttt{LinearAlgebra.mul!} as shown in Listing~\ref{lst:dotreduce}. In Figure~\ref{fig:exp4_innerprod_kernels_gilgamesh_vs_saturn}, the green lines show the time for each kernel invocation after this optimization was applied. 

\begin{figure}[htb]
  \centering
  \centerline{\includegraphics[width=\columnwidth]{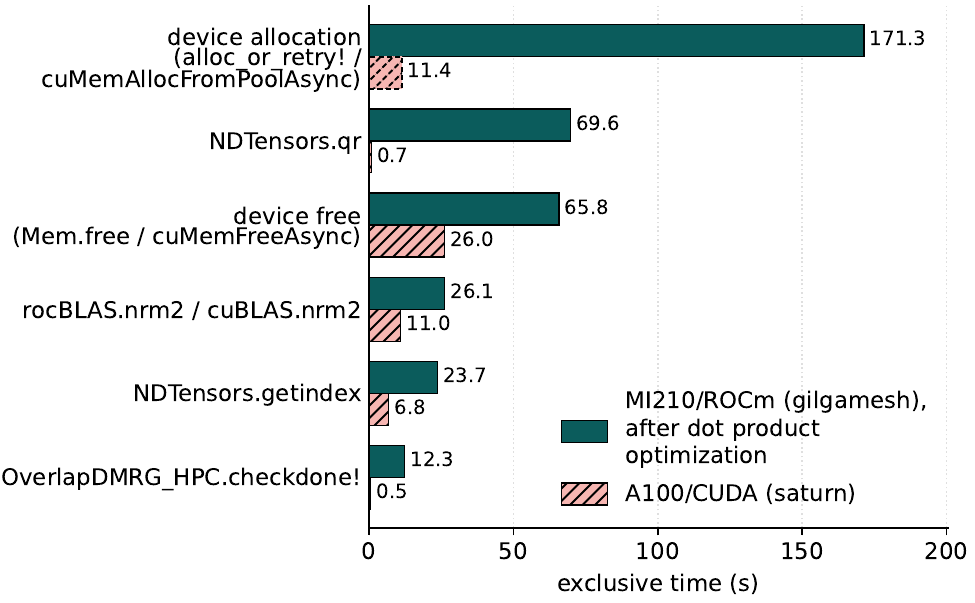}}
  \caption{Instrumented exclusive time collected by TAU of equivalent functions differing between CUDA and ROCm after the \texttt{dot\_reduce} optimization.}
  \label{fig:exp5_postfix_timers_gilgamesh_vs_saturn}
\end{figure}

\begin{lstlisting}[float=htb,caption={Replacing $1\mul1\mul k$ \texttt{DGEMM} with a dot product and reduction.},label={lst:dotreduce},literate={α}{{$\alpha$}}1 {β}{{$\beta$}}1]
function LinearAlgebra.mul!(C::ROCMatrix{Float64},
    A::Transpose{Float64,<:ROCMatrix{Float64}},
    B::ROCMatrix{Float64}, α::Number, β::Number)
  size(C) == (1, 1) && iszero(β) &&
    return fill!(C, α * dot(vec(parent(A)), vec(B)))
  LinearAlgebra.generic_matmatmul!(C, 'T', 'N', parent(A), B, α, β)
end
\end{lstlisting}

With that optimization applied, we collected another set of TAU profiles to look for remaining timers that continued to differ between CUDA and ROCm. Figure~\ref{fig:exp5_postfix_timers_gilgamesh_vs_saturn} shows the six timer pairs with the greatest difference after the \texttt{dot\_reduce} optimization. By far the greatest remaining difference was in time spent in functions that allocate device memory. On the ROCm version of the code, 171.3\,s were spent in \texttt{alloc\_or\_retry!}, while for the CUDA version only 11.4\,s were spent in \texttt{cuMemAllocFromPoolAsync}. \texttt{ITensors.jl} allocates a new device array for the result of nearly every contraction, permutation, and factorization, about 71{,}000 allocations per sweep on the MI210. While CUDA automatically allocated from a persistent pool, HIP's pool was emptied at every stream synchronization, greatly increasing the proportion of allocations that blocked on the host. 

\begin{figure}[htb]
  \centering
  \centerline{\includegraphics[width=\columnwidth]{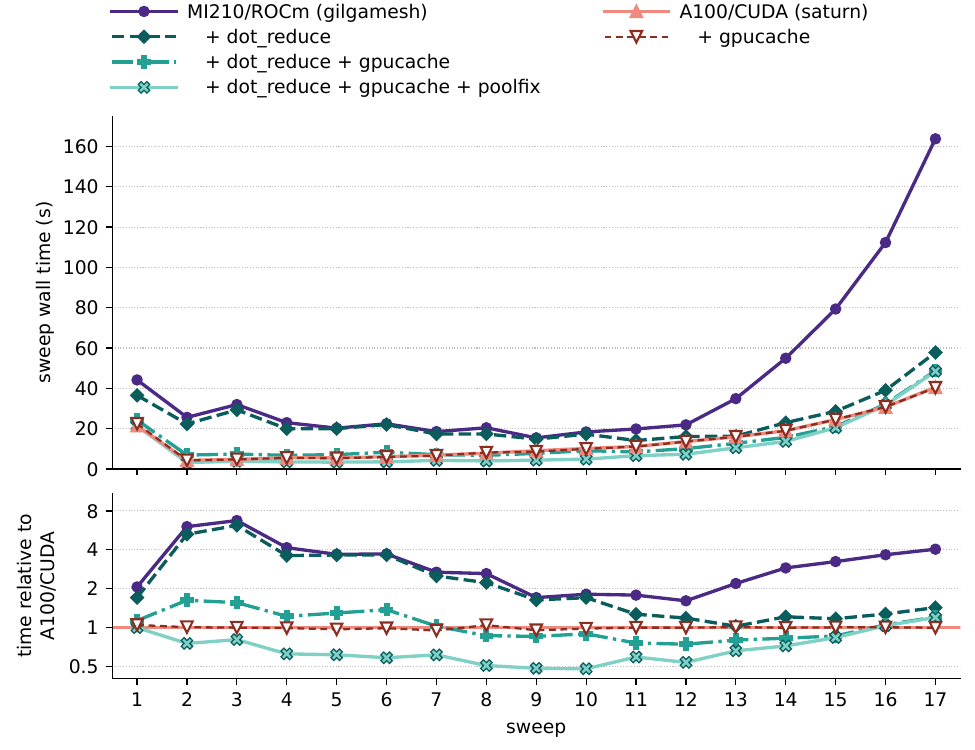}}
  \caption{Uninstrumented ROCm vs.\ CUDA sweep times and ratios.}
  \label{fig:exp6_sweep_times_gilgamesh_vs_saturn}
\end{figure}

Most of these allocations originate in \texttt{KrylovKit.jl}~\cite{krylovkitjl}, whose eigensolver repeatedly requests arrays of the same size. We reduced blocking allocations by wrapping the eigensolver in a \texttt{GPUArrays.AllocCache}~\cite{besard2019gpuarrays} (Listing~\ref{lst:gpucache}), emptied after each sweep. With this cache, the sum of the sweep times on the MI210 falls from 422\,s to 240\,s, equal to the A100.

\begin{figure}[htb]
  \centering
  \centerline{\includegraphics[width=\columnwidth]{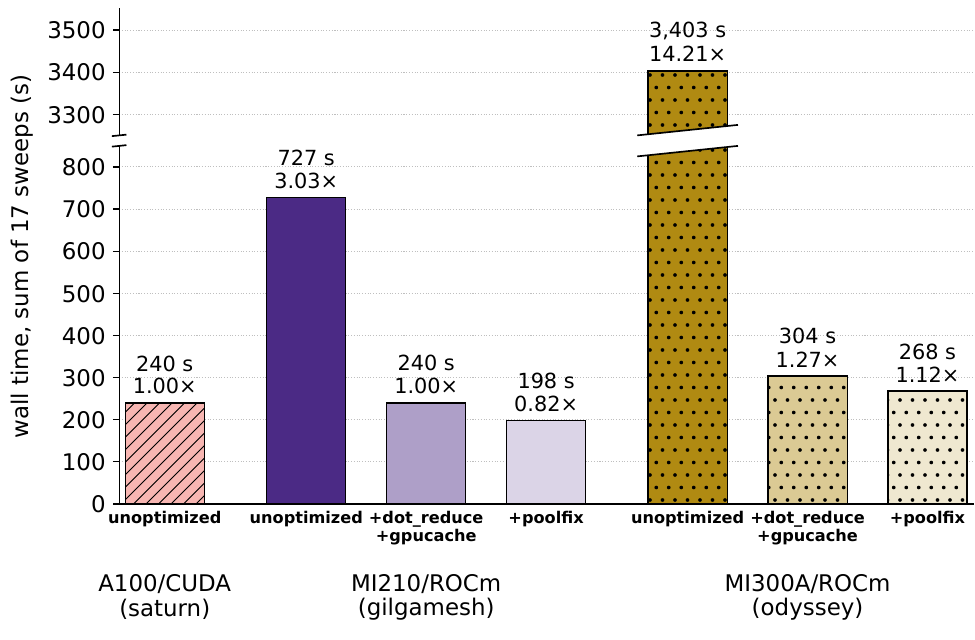}}
  \caption{Uninstrumented wallclock time for 17 sweeps on CUDA A100, ROCm MI210, and ROCm MI300A as optimizations are successively applied.}
  \label{fig:exp7_wallclock_gilgamesh_odyssey_saturn}
\end{figure}

\begin{lstlisting}[
  float=htb,
  caption={\texttt{GPUArrays} cache on \texttt{eigsolve} to reuse allocations per sweep.},
  label={lst:gpucache},
]
const CACHE = GPUArrays.AllocCache()
const Sel = KrylovKit.Selector
function KrylovKit.eigsolve(H::ITensorMPS.AbstractProjMPO,
    x, n::Int, which::Sel; kw...)
  GPUArrays.@cached CACHE begin
    vals, vecs, info = invoke(KrylovKit.eigsolve,
      Tuple{Any,Any,Int,Sel}, H, x, n, which; kw...)
    vals, [GPUArrays.@uncached copy(v) for v in vecs], info
  end
end
end_of_sweep() = GPUArrays.unsafe_free!(CACHE)
\end{lstlisting}

The allocation cache avoids some device allocations but does not speed up those that still occur. We found that HIP's default memory pool keeps freed buffers for reuse, as CUDA does. With the pool's default virtual memory heap, however, the code within HIP that trims the free list when a stream is synchronized never actually applies the threshold and unconditionally frees the entire list. To work around this issue, we apply an optimization to create a custom pool instead of using the default one. Listing~\ref{lst:poolfix} shows how we create the pool before the first device allocation and register it with \texttt{AMDGPU.jl}. The sum of the sweep times on the MI210 decreases from 240\,s to 195\,s, or $0.81\mul$ that of the A100, with this optimization. Figure~\ref{fig:exp6_sweep_times_gilgamesh_vs_saturn} shows the time per sweep and ratio compared to CUDA upon adding each successive optimization.

\begin{lstlisting}[
  float=htb,
  caption={Registering a custom \texttt{HIPMemoryPool} so the release threshold is honored instead of freeing the pool on every synchronization.},
  label={lst:poolfix},
]
function before_first_allocation(threshold::UInt64 = UInt64(4) << 30)
  dev = AMDGPU.device()
  pool = HIP.HIPMemoryPool(dev; max_size = UInt64(0),
    handle_type = HIP.hipMemHandleTypePosixFileDescriptor)
  HIP.attribute!(pool, HIP.hipMemPoolAttrReleaseThreshold, threshold)
  @lock Mem.MEMORY_POOLS.lock begin
    Mem.MEMORY_POOLS.payload[HIP.device_id(dev)] = pool
  end
  HIP.memory_pool!(dev, pool)
end
\end{lstlisting}

Finally, we evaluated the code on Odyssey, a system equipped with an AMD MI300A APU. This hardware had exhibited far worse memory allocation behavior: the unoptimized code, which ran in 240\,s on the A100, ran in 3{,}403\,s on the MI300A, or $14.21\mul$ that which was observed on CUDA. The same optimizations applied in the MI210 case were applied to the MI300A, reducing the wallclock time for 17 sweeps from 3{,}403\,s to 268\,s. Figure~\ref{fig:exp7_wallclock_gilgamesh_odyssey_saturn} summarizes the wallclock time for each configuration with and without optimization applied. 

Our performance optimization process for the GPU version of the code used TAU to uncover performance issues that lay below the application layer itself, and arose rather from the behavior of the underlying rocBLAS library and HIP runtime. Uncovering these issues relied upon TAU's ability to correlate measurements across layers, using host-side LLVM instrumentation to find where \texttt{NDTensors.getindex} was waiting on kernel completion and profiling at the CUPTI and ROCm level to identify differences in kernel and device allocator behavior across the platforms. We resolved the issues through three application-level overrides without modifying dependencies or vendor libraries. Together, the changes resulted in a speedup of $3.73\mul$ on the MI210 and $12.7\mul$ on the MI300A.


\section{Distributed Performance Optimization}
\label{sec:mpi-results}

We analyzed the distributed-memory MPI solver~\cite{blomquist2026subspaceenrichmentdistributedmemoryrealspace} on NERSC Perlmutter CPU nodes (Table~\ref{tab:perlmutter}) using parallel DMRG on the $12 \times 12$ Heisenberg lattice~\eqref{eq:2d_lattice}. Profiling runs executed 14 sweeps (bond dimension from 10 to 603), while uninstrumented runs used 18 sweeps (bond dimension up to 2{,}129).

\begin{table}[hbt]
  \centering
  \caption{NERSC Perlmutter CPU node configuration for MPI evaluation.}
  \label{tab:perlmutter}
  \footnotesize
  \setlength{\tabcolsep}{4pt}
  \begin{tabular}{@{}llll@{}}
    \toprule
    System       & HPE Cray EX         & OS    & SLES 15 \\
    CPU          & AMD EPYC 7763       & MPI   & Cray MPICH 9.1.0 \\
    CPU cores    & $2 \times 64$/node  & Julia & 1.12.1 \\
    Host memory  & 512\,GB/node        & BLAS  & OpenBLAS 0.3.29 \\
    Interconnect & HPE Slingshot 11    &       & \\
    \bottomrule
  \end{tabular}
\end{table}

\begin{figure}[htb]
  \centering
  \centerline{\includegraphics[width=\columnwidth]{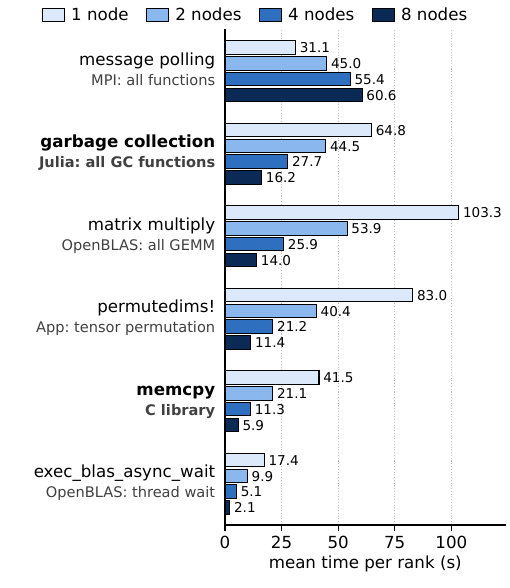}}
  \caption{Instrumented mean time per rank in top function categories for the MPI application with 2 ranks per node (one per socket). Individual timers for MPI, garbage collection, and OpenBLAS functions are aggregated.}
  \label{fig:exp8_top_functions_mpi_scaling_8N_ranked}
\end{figure}

\begin{figure}[htb]
  \centering
  \centerline{\includegraphics[width=\columnwidth]{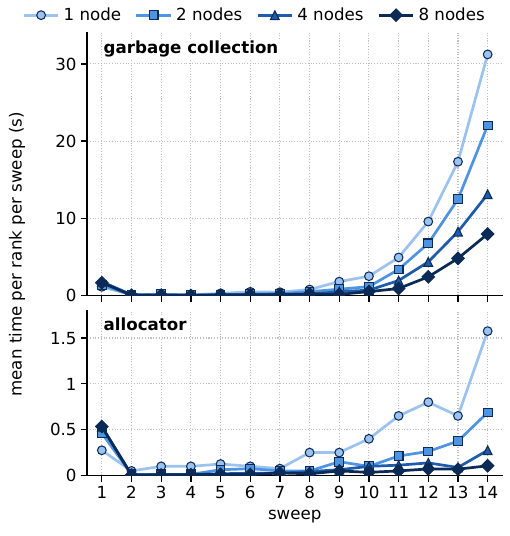}}
  \caption{Instrumented mean GC and allocation time per rank by sweep.}
  \label{fig:exp9_gc_time_by_sweep_mpi_scaling}
\end{figure}

We began the performance analysis by collecting profiles using sampling on 1, 2, 4, and 8 nodes of Perlmutter for the 14-sweep case with 2 ranks per node (one per socket), collecting samples at the application level, within the Julia runtime, and within native libraries. Figure~\ref{fig:exp8_top_functions_mpi_scaling_8N_ranked} summarizes the results for those categories of functions which accounted for the greatest proportion of the runtime. Among the top timers identified were garbage collection functions within the Julia runtime and the C library's \texttt{memcpy} function. As the MPI version of the code had annotations placed in the code using \texttt{TimerOutputs.jl}, we used TAU's wrapper for this library to collect phase profiles showing the time spent in Julia memory operations as a function of the sweep number. 

Without special handling, garbage collection would be treated as exclusive time of whichever instrumented function called the allocation triggering garbage collection. To better characterize where garbage collection occurs and the time spent in it, we developed a garbage collection monitor in TAU which uses the callbacks of Julia's GC extension interface, \texttt{julia\_gcext.h}, which is invoked by the runtime on the thread that triggered a collection. The pre-collection callback starts a TAU timer which is then stopped by the post-collection callback. Each collection therefore appears in the profile as a timer nested within the timer running when it was triggered.

\begin{figure}[htb]
  \centering
  \centerline{\includegraphics[width=\columnwidth]{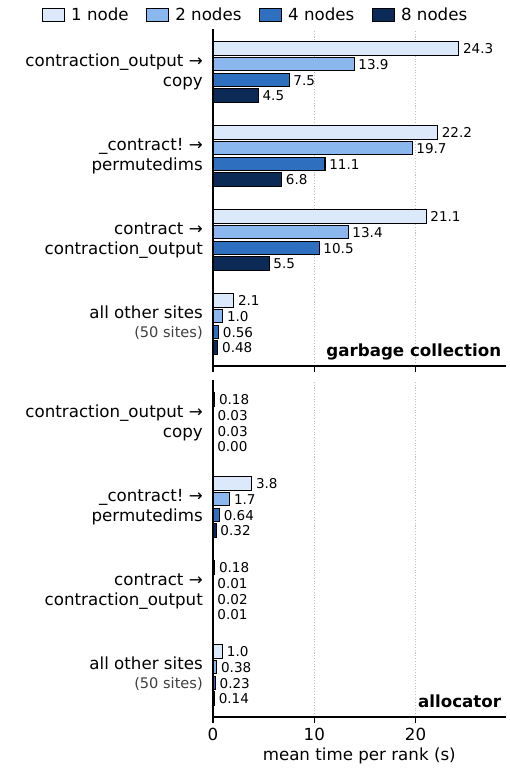}}
  \caption{Instrumented mean time in garbage collection and allocation at top callsites triggering garbage collection or allocation.}
  \label{fig:exp10_gc_sites_mpi_scaling}
\end{figure}

Figure~\ref{fig:exp9_gc_time_by_sweep_mpi_scaling} shows per-sweep garbage collection and allocator time. We then performed callpath profiling to identify the specific sites within the application where garbage collection and allocation were occurring. Figure~\ref{fig:exp10_gc_sites_mpi_scaling} shows the callpath profiles; the top sources of garbage collector invocations were in \texttt{contraction\_output} and \texttt{permutedims}, and in particular within a \texttt{copy} operation within \texttt{contraction\_output}. 

Analysis of the contraction implementation revealed two possible optimizations. Listing~\ref{lst:output-copy-original} shows the function which allocates storage for a tensor in \texttt{NDTensors.jl}. It first allocates backing storage and then wraps the storage in a \texttt{Tensor} object, the constructor for which defaults to \texttt{NeverAlias()}, forcing a copy of the backing storage when creating the wrapper. The storage of every contraction result is therefore allocated \emph{twice}, with its uninitialized contents being copied from the first allocation to the second with \texttt{memcpy} before anything has been computed. This unnecessary copy represented substantially all of the time observed in \texttt{memcpy} in the profile shown earlier in Figure~\ref{fig:exp8_top_functions_mpi_scaling_8N_ranked}. In the
allocation profile of one sweep on one node these copies represented 21--28\,\% of all bytes allocated.

\begin{figure}[htb]
  \centering
  \centerline{\includegraphics[width=\columnwidth]{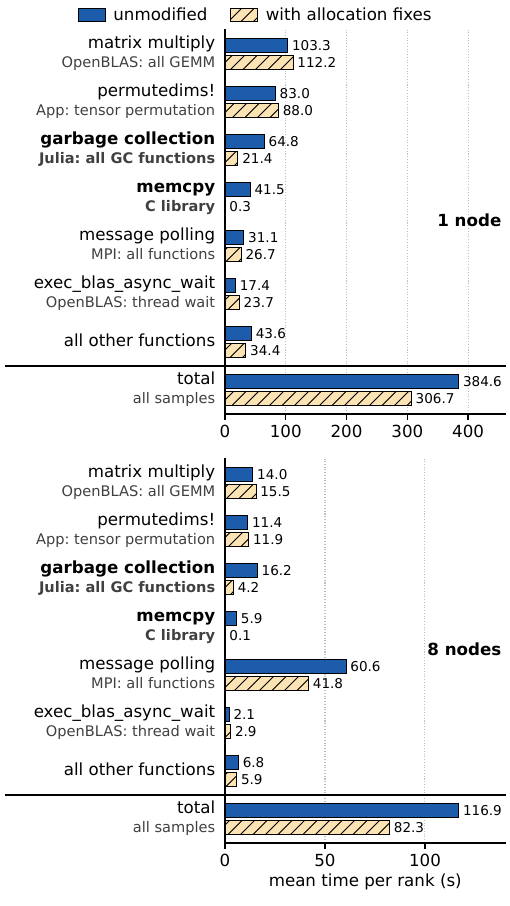}}
  \caption{Instrumented mean time per rank in top function categories for the MPI application with 2 ranks per node (one per socket) before and after the \texttt{memcpy} and memory pool optimizations.}
  \label{fig:exp11_top_functions_before_after_mpi}
\end{figure}

\begin{lstlisting}[
  float=!htb,
  caption={Original \texttt{NDTensors.similar} (defaulting to \texttt{NeverAlias()}, copying newly allocated storage) vs.\ \texttt{AllowAlias()} replacement.},
  label={lst:output-copy-original},
]
# Original version
function similar(T::Type{<:BlockSparseTensor},
    offsets::BlockOffsets, dims::Tuple)
  Tensor(similar(storagetype(T), offsets, dims), dims)
end
Tensor(storage::TensorStorage, inds::Tuple) =
  Tensor(NeverAlias(), storage, inds)
Tensor(::NeverAlias, storage::TensorStorage, inds::Tuple) =
  Tensor(AllowAlias(), copy(storage), inds)
# Optimized replacement reusing storage via AllowAlias()
function NDTensors.similar(T::Type{<:BlockSparseTensor},
    offsets::BlockOffsets, dims::Tuple)
  storage = NDTensors.similar(storagetype(T), offsets, dims)
  Tensor(AllowAlias(), storage, dims)
end
\end{lstlisting}

To avoid the unnecessary copy, we replace the default implementation of \texttt{NDTensors.similar} with a version which explicitly uses \texttt{AllowAlias()} so that the allocated storage is reused in constructing the \texttt{Tensor}, as shown in the replacement in Listing~\ref{lst:output-copy-original}. With this optimization, the time spent in \texttt{memcpy} on 1 node drops from 41.5\,s to 0.3\,s; however, there is no effect on time spent in garbage collection.

Collecting a trace of \texttt{contraction\_output} and its children shows that garbage collection is triggered from repeated allocations of intermediate storage during a left fold within the contraction. To avoid these intermediate allocations, we implemented a cache which reuses a pair of tensors within the fold. Listing~\ref{lst:chain-buffers} shows the implementation of the caching allocator. \texttt{contract}'s implementation is replaced with a loop that, before every step except the last, selects one of the two pre-allocated buffers, alternating between them, and the optimization of \texttt{NDTensors.similar} we previously made is extended such that the storage of the next result is placed in that buffer instead of being allocated.

\begin{table*}[t]
  \centering
  \caption{Uninstrumented sweep times for unmodified and optimized MPI variants over 18 sweeps on Perlmutter.}
  \label{tab:mpi-sweep-times}
  \definecolor{t3unmodhead}{HTML}{CDE2FB}
  \definecolor{t3unmod}{HTML}{EEF5FD}
  \definecolor{t3opthead}{HTML}{F9D3C2}
  \definecolor{t3opt}{HTML}{FDF0EA}
  \definecolor{t3spdhead}{HTML}{F0A988}
  \definecolor{t3spd}{HTML}{F9D5C4}
  \scriptsize
  \setlength{\tabcolsep}{2.5pt}
  \setlength{\aboverulesep}{0pt}\setlength{\belowrulesep}{0pt}
  \renewcommand{\arraystretch}{1.0}
  \begin{adjustbox}{width=\textwidth}
  \begin{tabular}{@{}>{\bfseries}rr>{\columncolor{t3unmod}}r>{\columncolor{t3opt}}r>{\columncolor{t3spd}\bfseries}r>{\columncolor{t3unmod}}r>{\columncolor{t3opt}}r>{\columncolor{t3spd}\bfseries}r>{\columncolor{t3unmod}}r>{\columncolor{t3opt}}r>{\columncolor{t3spd}\bfseries}r>{\columncolor{t3unmod}}r>{\columncolor{t3opt}}r>{\columncolor{t3spd}\bfseries}r>{\columncolor{t3unmod}}r>{\columncolor{t3opt}}r>{\columncolor{t3spd}\bfseries}r}
  \toprule
  \multicolumn{2}{c}{} & \multicolumn{3}{c}{\textbf{1 node}} & \multicolumn{3}{c}{\textbf{2 nodes}} & \multicolumn{3}{c}{\textbf{4 nodes}} & \multicolumn{3}{c}{\textbf{8 nodes}} & \multicolumn{3}{c}{\textbf{16 nodes}} \\
  \cmidrule(lr){3-5} \cmidrule(lr){6-8} \cmidrule(lr){9-11} \cmidrule(lr){12-14} \cmidrule(lr){15-17}
  sweep & {\boldmath$\chi$} & \cellcolor{t3unmodhead}\textbf{unmod.} & \cellcolor{t3opthead}\textbf{opt.} & \cellcolor{t3spdhead}{\textbf{speedup}} & \cellcolor{t3unmodhead}\textbf{unmod.} & \cellcolor{t3opthead}\textbf{opt.} & \cellcolor{t3spdhead}{\textbf{speedup}} & \cellcolor{t3unmodhead}\textbf{unmod.} & \cellcolor{t3opthead}\textbf{opt.} & \cellcolor{t3spdhead}{\textbf{speedup}} & \cellcolor{t3unmodhead}\textbf{unmod.} & \cellcolor{t3opthead}\textbf{opt.} & \cellcolor{t3spdhead}{\textbf{speedup}} & \cellcolor{t3unmodhead}\textbf{unmod.} & \cellcolor{t3opthead}\textbf{opt.} & \cellcolor{t3spdhead}{\textbf{speedup}} \\
  \midrule
  1 & 10 & 56.28 & 56.60 & 0.99 & 69.01 & 68.72 & 1.00 & 78.34 & 78.72 & 1.00 & 113.41 & 112.90 & 1.00 & 181.68 & 181.12 & 1.00 \\
  2 & 14 & 0.99 & 0.98 & 1.01 & 1.06 & 0.69 & 1.55 & 0.54 & 0.80 & 0.67 & 0.48 & 0.43 & 1.11 & 1.13 & 0.78 & 1.45 \\
  3 & 19 & 0.98 & 0.94 & 1.04 & 0.58 & 0.56 & 1.04 & 0.40 & 0.39 & 1.04 & 0.34 & 0.33 & 1.03 & 0.42 & 3.26 & 0.13 \\
  4 & 26 & 1.19 & 1.11 & 1.08 & 0.71 & 0.66 & 1.07 & 0.45 & 0.42 & 1.07 & 0.36 & 0.34 & 1.06 & 0.34 & 1.55 & 0.22 \\
  5 & 35 & 1.48 & 1.31 & 1.12 & 0.88 & 0.82 & 1.08 & 0.56 & 0.51 & 1.09 & 0.72 & 0.39 & 1.83 & 0.36 & 1.06 & 0.34 \\
  6 & 48 & 2.34 & 2.00 & 1.17 & 1.17 & 0.98 & 1.19 & 1.00 & 0.64 & 1.57 & 0.57 & 0.48 & 1.20 & 0.46 & 0.41 & 1.13 \\
  7 & 66 & 3.09 & 2.22 & 1.39 & 1.88 & 1.56 & 1.20 & 1.03 & 0.84 & 1.22 & 1.15 & 0.65 & 1.78 & 0.66 & 0.56 & 1.19 \\
  8 & 91 & 4.74 & 3.85 & 1.23 & 3.25 & 2.50 & 1.30 & 2.57 & 1.89 & 1.36 & 1.26 & 1.22 & 1.03 & 1.04 & 0.82 & 1.27 \\
  9 & 125 & 7.70 & 6.40 & 1.20 & 4.76 & 3.74 & 1.27 & 3.37 & 2.23 & 1.51 & 2.59 & 2.05 & 1.26 & 2.08 & 1.54 & 1.35 \\
  10 & 171 & 14.84 & 11.64 & 1.27 & 7.97 & 6.55 & 1.22 & 5.31 & 4.61 & 1.15 & 4.30 & 3.04 & 1.42 & 4.09 & 2.73 & 1.50 \\
  11 & 234 & 24.60 & 20.84 & 1.18 & 14.92 & 11.98 & 1.25 & 9.87 & 7.10 & 1.39 & 7.07 & 5.19 & 1.36 & 5.52 & 5.53 & 1.00 \\
  12 & 321 & 47.09 & 36.70 & 1.28 & 27.85 & 20.88 & 1.33 & 18.00 & 13.05 & 1.38 & 14.17 & 9.32 & 1.52 & 11.58 & 8.71 & 1.33 \\
  13 & 440 & 83.93 & 64.73 & 1.30 & 53.62 & 37.45 & 1.43 & 35.00 & 25.11 & 1.39 & 26.99 & 18.27 & 1.48 & 23.92 & 23.36 & 1.02 \\
  14 & 603 & 145.87 & 110.12 & 1.32 & 93.58 & 66.20 & 1.41 & 63.37 & 44.38 & 1.43 & 46.66 & 31.68 & 1.47 & 42.07 & 28.36 & 1.48 \\
  15 & 827 & 242.68 & 177.56 & 1.37 & 156.78 & 107.78 & 1.45 & 107.01 & 74.03 & 1.45 & 80.85 & 53.58 & 1.51 & 73.93 & 47.22 & 1.57 \\
  16 & 1133 & 409.18 & 287.69 & 1.42 & 262.40 & 175.07 & 1.50 & 183.58 & 122.86 & 1.49 & 143.70 & 87.10 & 1.65 & 129.75 & 75.66 & 1.71 \\
  17 & 1553 & 709.37 & 476.12 & 1.49 & 449.73 & 299.94 & 1.50 & 307.80 & 205.67 & 1.50 & 239.09 & 145.33 & 1.65 & 209.53 & 122.74 & 1.71 \\
  18 & 2129 & 1275.71 & 846.62 & 1.51 & 774.57 & 505.98 & 1.53 & 498.12 & 355.21 & 1.40 & 377.69 & 235.79 & 1.60 & 330.10 & 209.20 & 1.58 \\
  \midrule
  \multicolumn{2}{@{}l}{\textbf{sweeps 2--18}} & 2975.8 & 2050.8 & 1.45 & 1855.7 & 1243.3 & 1.49 & 1238.0 & 859.7 & 1.44 & 948.0 & 595.2 & 1.59 & 837.0 & 533.5 & 1.57 \\
  \multicolumn{2}{@{}l}{\textbf{sweeps 1--18}} & 3032.1 & 2107.4 & 1.44 & 1924.7 & 1312.1 & 1.47 & 1316.3 & 938.5 & 1.40 & 1061.4 & 708.1 & 1.50 & 1018.7 & 714.6 & 1.43 \\
  \multicolumn{2}{@{}l}{\textbf{whole job}} & 3180 & 2254 & 1.41 & 2110 & 1457 & 1.45 & 1464 & 1091 & 1.34 & 1208 & 854 & 1.41 & 1176 & 862 & 1.36 \\
  \bottomrule
  \end{tabular}
  \end{adjustbox}
\end{table*}

\begin{lstlisting}[
  float=htb,
  caption={Avoiding intermediate allocations in a contraction chain by reusing two buffers and copying out only the final result.},
  label={lst:chain-buffers},
]
const SLOTS = [Memory{Float64}(undef, 0) for _ in 1:2]
const NEXT = Ref(0)
function NDTensors.similar(T::Type{<:BlockSparseTensor},
    offsets::BlockOffsets, dims::Tuple)
  S, n, k = storagetype(T), nnz(offsets, dims), NEXT[]
  NEXT[] = 0
  if k == 0 || datatype(S) != Vector{Float64}
    storage = NDTensors.similar(S, offsets, dims)
  else
    if length(SLOTS[k]) < n
      len = max(n, div(5 * length(SLOTS[k]), 4))
      SLOTS[k] = Memory{Float64}(undef, len)
    end
    data = Base.wrap(Array, memoryref(SLOTS[k]), (n,))
    storage = BlockSparse(data, offsets)
  end
  Tensor(AllowAlias(), storage, dims)
end
const Chain = Union{Vector{ITensor},Tuple{Vararg{ITensor}}}
function ITensors.contract(As::Chain)
  A = As[1]
  for k in 2:length(As)
    NEXT[] = k < length(As) ? 1 + isodd(k) : 0
    A = contract(A, As[k])
  end
  NEXT[] = 0
  A
end
\end{lstlisting}

The combination of the two optimizations reduced the time of sweeps 2--18 on eight nodes by 37\,\% (from 948.0\,s to 595.2\,s, a $1.59\mul$ speedup, or $1.50\mul$ across all 18 sweeps) and peak memory per rank by 11\,\%. Figure~\ref{fig:exp11_top_functions_before_after_mpi} shows the resulting changes across the categories from Figure~\ref{fig:exp8_top_functions_mpi_scaling_8N_ranked}.

We then evaluated the effect of these optimizations over 18 sweeps on 1, 2, 4, 8, and 16 nodes of Perlmutter. The optimizations provided continued benefit beyond 14 sweeps, as later sweeps at larger bond dimensions carry out larger allocations. Table~\ref{tab:mpi-sweep-times} reports the unoptimized and optimized sweep times and speedups.

Combining TAU sampling, \texttt{TimerOutputs.jl} phase profiling, and Julia GC monitoring revealed that unnecessary copies of uninitialized data and repeated intermediate allocations accounted for a large share of runtime. Two application-level patches resolved both issues without modifying dependencies, achieving a $1.59\mul$ speedup for sweeps 2--18 on 8 nodes.


\section{Conclusion}
\label{sec:conclusion}

We have extended the TAU Performance System with native support for Julia to support the collection of performance data spanning Julia code, the Julia runtime, the underlying C standard library, native linear algebra libraries, MPI, and CUDA and ROCm GPUs. Combining code annotations, LLVM IR rewriting, library wrappers, and garbage collector instrumentation, we applied TAU to an \texttt{ITensors.jl}-based DMRG solver, identifying bottlenecks that were not obvious from application-level timing alone and allowing development of patches overriding the behavior of \texttt{ITensors.jl} and \texttt{AMDGPU.jl} to resolve these performance issues. In future work, we will apply these same techniques to the optimization of a distributed multi-GPU version of the code.

\section*{Use of Generative Language Model Review}
We used a Generative Language Model-based assistant to review the manuscript and provide feedback on clarity, structure, and presentation. The authors reviewed and incorporated suggestions at their discretion and remain fully responsible for the manuscript's content.

\section*{Acknowledgments}
\blindredact{Acknowledgments omitted for review.}{%
This work was supported by the U.S. Department of Energy through the Los Alamos National Laboratory. Los Alamos National Laboratory is operated by Triad National Security, LLC, for the National Nuclear Security Administration of U.S. Department of Energy (Contract No. 89233218CNA000001). LA-UR-26-31179. E.P. was supported by the Laboratory Directed Research and Development program of Los Alamos National Laboratory under project number 20270705MFR. 
The work on Julia support in TAU was based upon work supported by the NNSA LLNL Contract 674682 and the National Aeronautics and Space Administration under Contract Number 80NSSC27C0007.
This work used the computational resources of the Oregon Advanced Computing Institute for Science and Society at the University of Oregon.
This research used resources of the National Energy Research Scientific Computing Center (NERSC), a Department of Energy User Facility (project m3896-2026).
}

\FloatBarrier
\clearpage
\IEEEtriggeratref{50}
\bibliographystyle{IEEEtran}
\bibliography{refs}

@misc{nersc_perlmutter,
  author = {{National Energy Research Scientific Computing Center}},
  title  = {Perlmutter},
  year   = {2021},
  url    = {https://www.nersc.gov/systems/perlmutter/}
}

@incollection{rohl2023likwid5,
  author    = {R{\"o}hl, Thomas and Gruber, Thomas and Hager, Georg and Eitzinger, Jan and Wellein, Gerhard},
  title     = {{LIKWID 5}: A Performance Tool Suite for the {HPC} Community},
  booktitle = {Tools for High Performance Computing 2022},
  year      = {2023},
  publisher = {Springer Nature Switzerland},
  pages     = {101--121},
  editor    = {Kn{\"u}pfer, Andreas and Jurenz, Matthias and an Mey, Dieter},
  series    = {Lecture Notes in Computer Science},
  volume    = {13892},
  doi       = {10.1007/978-3-031-31132-4_6},
  url       = {https://doi.org/10.1007/978-3-031-31132-4_6}
}

@article{Shende2006,
author = {Sameer S. Shende and Allen D. Malony},
title ={The {TAU} Parallel Performance System},
journal = {The International Journal of High Performance Computing Applications},
volume = {20},
number = {2},
pages = {287-311},
year = {2006},
doi = {10.1177/1094342006064482},
URL = {https://doi.org/10.1177/1094342006064482},
eprint = {https://doi.org/10.1177/1094342006064482}
}

@article{tau-exascale,
  author = {K. Huck and S. Shende and A. Malony and C. Coti and W. Spear and J. Alcaraz and D. Yokelson and S. Ramesh and Monil, M. A. H. and C. Wood and N. Chaimov and C. Durbin and A. Johnson and J. Lambert and I. Beekman},
  title = {Preparing the {TAU} Performance System for Exascale and Beyond},
  journal = {International Journal of High Performance Computing Applications},
volume = {39},
number = {4},
pages = {532-552},
  year = 2025,
  doi = {10.1177/10943420251334456},
  url = {https://doi.org/10.1177/10943420251334456}
}

@incollection{terpstra2010collecting,
  title={Collecting performance data with {PAPI-C}},
  author={Terpstra, Dan and Jagode, Heike and You, Haihang and Dongarra, Jack},
  booktitle={Tools for High Performance Computing 2009},
  pages={157--173},
  year={2010},
  publisher={Springer},
  doi={10.1007/978-3-642-11261-4_11},
  url={https://doi.org/10.1007/978-3-642-11261-4_11}
}

@inproceedings{pdt,
  author	= {K. Lindlan and J. Cuny and A. D. Malony and S. Shende
                  and B. Mohr and R. Rivenburgh and C. Rasmussen},
  title		= {A Tool Framework for Static and Dynamic
                  Analysis of Object-Oriented Software with
                  Templates}, 
  booktitle	= {Proceedings of the ACM/IEEE Conference on Supercomputing (SC2000)},
  year		= {2000},
  doi       = {10.1109/SC.2000.10052},
  url       = {https://ieeexplore.ieee.org/document/1592762}
}

@article{bezanson_julia_2017,
	title = {Julia: A Fresh Approach to Numerical Computing},
	volume = {59},
	url = {https://epubs.siam.org/doi/10.1137/141000671},
	doi = {10.1137/141000671},
	pages = {65--98},
	number = {1},
	journal = {{SIAM} Review},
	author = {Bezanson, Jeff and Edelman, Alan and Karpinski, Stefan and Shah, Viral B.},
	year = {2017},
}

@inproceedings{score-p,
	Author = {D. an Mey and S. Biersdorff and C. Bischof and K. Diethelm and D. Eschweiler and M. Gerndt and A. Kn{\"{u}}pfer and D. Lorenz and A. Malony and W. Nagel and Y. Oleynik and C. R{\"{o}}ssel and P. Saviankou and D. Schmidl and S. Shende and M. Wagner and B. Wesarg and F. Wolf},
	Booktitle = {Proceedings of the CiHPC: Competence in High Performance Computing, HPC Status Konferenz der Gau{\ss}-Allianz e.V., Schwetzingen, Germany, June 2010},
	Organization = {Gau{\ss}-Allianz},
	Pages = {85--97},
	Publisher = {Springer},
	Title = {{Score-P}: {A} Unified Performance Measurement System for Petascale Applications},
	Year = {2012},
	Doi = {10.1007/978-3-642-24025-6_8},
	Url = {https://doi.org/10.1007/978-3-642-24025-6_8}}

@misc{scorep-julia,
    author={{Paderborn Center for Parallel Computing}},
    title={{ScoreP.jl}},
    howpublished={\url{https://juliapackages.com/p/scorep}}
}

@misc{julia_llvm,
    author = {{Julia Programming Language}},
    title = {{Overview of Julia to LLVM Interface}},
    howpublished = {\url{https://docs.julialang.org/en/v1/devdocs/llvm/}}
}

@misc{julia_external_profile,
    author = {{Julia Programming Language}},
    title = {{External Profiling}},
    howpublished = {\url{https://docs.julialang.org/en/v1/devdocs/external_profilers/}}
}

@misc{julia_c_interface,
    author = {{Julia Programming Language}},
    title = {{C Interface}},
    howpublished = {\url{https://docs.julialang.org/en/v1/base/c/}}
}

@article{byrne_mpijl, doi = {10.21105/jcon.00068}, url = {https://proceedings.juliacon.org/papers/10.21105/jcon.00068}, year = {2021}, publisher = {The Open Journal}, volume = {1}, number = {1}, pages = {68}, author = {Simon Byrne and Lucas C. Wilcox and Valentin Churavy}, title = {{MPI.jl}: {Julia} bindings for the {Message Passing Interface}}, journal = {Proceedings of the JuliaCon Conferences} }

@misc{julia_distributed,
    author = {{Julia Programming Language}},
    title = {{Standard Library - Distributed Computing}},
    howpublished = {\url{https://docs.julialang.org/en/v1/stdlib/Distributed/}}
}

@misc{ittnotify,
author={{Intel Corporation}},
title={{Intel\textsuperscript{\textregistered} Instrumentation and Tracing Technology (ITT) and Just-In-Time (JIT) APIs}},
howpublished={\url{https://github.com/intel/ittapi}}
}

@article{itensor,
	title={The {ITensor} Software Library for Tensor Network Calculations},
	author={Matthew Fishman and Steven R. White and E. Miles Stoudenmire},
	journal={SciPost Phys. Codebases},
	pages={4},
	year={2022},
	publisher={SciPost},
	doi={10.21468/SciPostPhysCodeb.4},
	url={https://scipost.org/10.21468/SciPostPhysCodeb.4}
}

@article{itensor-r0.3,
	title={Codebase release 0.3 for {ITensor}},
	author={Matthew Fishman and Steven R. White and E. Miles Stoudenmire},
	journal={SciPost Phys. Codebases},
	pages={4-r0.3},
	year={2022},
	publisher={SciPost},
	doi={10.21468/SciPostPhysCodeb.4-r0.3},
	url={https://scipost.org/10.21468/SciPostPhysCodeb.4-r0.3}
}

@article{PhysRevLett.72.1096,
  title = {Spin correlations in the {2D} {Heisenberg} antiferromagnet {$\mathrm{Sr}_2\mathrm{CuO}_2\mathrm{Cl}_2$}: Neutron scattering, {Monte Carlo} simulation, and theory},
  author = {Greven, M. and Birgeneau, R. J. and Endoh, Y. and Kastner, M. A. and Keimer, B. and Matsuda, M. and Shirane, G. and Thurston, T. R.},
  journal = {Phys. Rev. Lett.},
  volume = {72},
  issue = {7},
  pages = {1096--1099},
  numpages = {0},
  year = {1994},
  month = feb,
  publisher = {American Physical Society},
  doi = {10.1103/PhysRevLett.72.1096},
  url = {https://link.aps.org/doi/10.1103/PhysRevLett.72.1096}
}

@article{PhysRevLett.86.3144,
  title = {Critical Spin Dynamics of the {2D} Quantum {Heisenberg} Antiferromagnets {$\mathrm{Sr}_2\mathrm{CuO}_2\mathrm{Cl}_2$} and {$\mathrm{Sr}_2\mathrm{Cu}_3\mathrm{O}_4\mathrm{Cl}_2$}},
  author = {Kim, Y. J. and Birgeneau, R. J. and Chou, F. C. and Erwin, R. W. and Kastner, M. A.},
  journal = {Phys. Rev. Lett.},
  volume = {86},
  issue = {14},
  pages = {3144--3147},
  numpages = {0},
  year = {2001},
  month = apr,
  publisher = {American Physical Society},
  doi = {10.1103/PhysRevLett.86.3144},
  url = {https://link.aps.org/doi/10.1103/PhysRevLett.86.3144}
}

@article{White:1992,
  title = {Density matrix formulation for quantum renormalization groups},
  author = {White, Steven R.},
  journal = {Phys. Rev. Lett.},
  volume = {69},
  issue = {19},
  pages = {2863--2866},
  numpages = {0},
  year = {1992},
  month = nov,
  publisher = {American Physical Society},
  doi = {10.1103/PhysRevLett.69.2863},
  url = {https://link.aps.org/doi/10.1103/PhysRevLett.69.2863}
}

@article{White:1993,
  title = {Density-matrix algorithms for quantum renormalization groups},
  author = {White, Steven R.},
  journal = {Phys. Rev. B},
  volume = {48},
  issue = {14},
  pages = {10345--10356},
  numpages = {0},
  year = {1993},
  month = oct,
  publisher = {American Physical Society},
  doi = {10.1103/PhysRevB.48.10345},
  url = {https://link.aps.org/doi/10.1103/PhysRevB.48.10345}
}

@article{PRXQuantum.5.040339,
  title = {Initial State Preparation for Quantum Chemistry on Quantum Computers},
  author = {Fomichev, Stepan and Hejazi, Kasra and Zini, Modjtaba Shokrian and Kiser, Matthew and Fraxanet, Joana and Casares, Pablo Antonio Moreno and Delgado, Alain and Huh, Joonsuk and Voigt, Arne-Christian and Mueller, Jonathan E. and Arrazola, Juan Miguel},
  journal = {PRX Quantum},
  volume = {5},
  issue = {4},
  pages = {040339},
  numpages = {37},
  year = {2024},
  month = dec,
  publisher = {American Physical Society},
  doi = {10.1103/PRXQuantum.5.040339},
  url = {https://link.aps.org/doi/10.1103/PRXQuantum.5.040339}
}

@article{Shibata_1997,
   title={Thermodynamics of the Anisotropic {Heisenberg} Chain Calculated by the Density Matrix Renormalization Group Method},
   volume={66},
   ISSN={1347-4073},
   url={http://dx.doi.org/10.1143/JPSJ.66.2221},
   DOI={10.1143/jpsj.66.2221},
   number={8},
   journal={Journal of the Physical Society of Japan},
   publisher={Physical Society of Japan},
   author={Shibata, Naokazu},
   year={1997},
   month=aug, pages={2221--2223} }

@article{PRXQuantum.4.020304,
  title = {Density-Matrix Renormalization Group Algorithm for Simulating Quantum Circuits with a Finite Fidelity},
  author = {Ayral, Thomas and Louvet, Thibaud and Zhou, Yiqing and Lambert, Cyprien and Stoudenmire, E. Miles and Waintal, Xavier},
  journal = {PRX Quantum},
  volume = {4},
  issue = {2},
  pages = {020304},
  numpages = {26},
  year = {2023},
  month = apr,
  publisher = {American Physical Society},
  doi = {10.1103/PRXQuantum.4.020304},
  url = {https://link.aps.org/doi/10.1103/PRXQuantum.4.020304}
}

@article{Waintal_2026,
   title={Who can compete with quantum computers? {Lecture} notes on quantum inspired tensor networks computational techniques},
   ISSN={2590-1990},
   url={http://dx.doi.org/10.21468/SciPostPhysLectNotes.133},
   DOI={10.21468/scipostphyslectnotes.133},
   journal={SciPost Physics Lecture Notes},
   publisher={Stichting SciPost},
   author={Waintal, Xavier and Huang, Chen-How and Groth, Christoph W.},
   year={2026},
   month=aug }

@article{Zheng_2017,
   title={Stripe order in the underdoped region of the two-dimensional {Hubbard} model},
   volume={358},
   ISSN={1095-9203},
   url={http://dx.doi.org/10.1126/science.aam7127},
   DOI={10.1126/science.aam7127},
   number={6367},
   journal={Science},
   publisher={American Association for the Advancement of Science (AAAS)},
   author={Zheng, Bo-Xiao and Chung, Chia-Min and Corboz, Philippe and Ehlers, Georg and Qin, Ming-Pu and Noack, Reinhard M. and Shi, Hao and White, Steven R. and Zhang, Shiwei and Chan, Garnet Kin-Lic},
   year={2017},
   month=dec, pages={1155--1160} }

@article{Schuch_2008,
   title={Computational Difficulty of Finding Matrix Product Ground States},
   volume={100},
   ISSN={1079-7114},
   url={http://dx.doi.org/10.1103/PhysRevLett.100.250501},
   DOI={10.1103/physrevlett.100.250501},
   number={25},
   journal={Physical Review Letters},
   publisher={American Physical Society (APS)},
   author={Schuch, Norbert and Cirac, Ignacio and Verstraete, Frank},
   year={2008},
   month=jun }

@article{kempe2006complexity,
  title={The complexity of the local {Hamiltonian} problem},
  author={Kempe, Julia and Kitaev, Alexei and Regev, Oded},
  journal={{SIAM} Journal on Computing},
  volume={35},
  number={5},
  pages={1070--1097},
  year={2006},
  publisher={SIAM},
  doi={10.1137/S0097539704445226},
  url={https://doi.org/10.1137/S0097539704445226}
}

@misc{sanchez2025extrae,
  author        = {Sanchez-Ramirez, Sergio and Giordano, Mos{\`e}},
  title         = {{Extrae.jl}: {Julia} bindings for the {Extrae} {HPC} Profiler},
  year          = {2025},
  month         = apr,
  eprint        = {2504.12087},
  archiveprefix = {arXiv},
  primaryclass  = {cs.DC},
  howpublished  = {arXiv:2504.12087},
  url           = {https://arxiv.org/abs/2504.12087}
}

@misc{likwidjl,
  author       = {{Paderborn Center for Parallel Computing}},
  title        = {{LIKWID.jl}: {Julia} wrapper for the performance monitoring and benchmarking suite {LIKWID}},
  howpublished = {\url{https://github.com/JuliaPerf/LIKWID.jl}}
}

@misc{nvtxjl,
  author       = {{JuliaGPU}},
  title        = {{NVTX.jl}: {Julia} bindings to the {NVIDIA Tools Extension} Library},
  howpublished = {\url{https://github.com/JuliaGPU/NVTX.jl}}
}

@misc{intelittjl,
  author       = {{JuliaPerf}},
  title        = {{IntelITT.jl}},
  howpublished = {\url{https://github.com/JuliaPerf/IntelITT.jl}}
}

@misc{papijl,
  author       = {{JuliaPerf}},
  title        = {{PAPI.jl}: {Julia} bindings for the {PAPI} hardware performance counters library},
  howpublished = {\url{https://github.com/JuliaPerf/PAPI.jl}}
}

@misc{linuxperfjl,
  author       = {{JuliaPerf}},
  title        = {{LinuxPerf.jl}},
  howpublished = {\url{https://github.com/JuliaPerf/LinuxPerf.jl}}
}

@misc{tracyjl,
  author       = {{Tracy.jl Contributors}},
  title        = {{Tracy.jl}: A convenient interface for using {Tracy} from within {Julia} code},
  howpublished = {\url{https://github.com/topolarity/Tracy.jl}}
}

@article{pelenitsyn2021typestability,
  author    = {Pelenitsyn, Artem and Belyakova, Julia and Chung, Benjamin and Tate, Ross and Vitek, Jan},
  title     = {Type stability in {Julia}: avoiding performance pathologies in {JIT} compilation},
  journal   = {Proceedings of the ACM on Programming Languages},
  volume    = {5},
  number    = {OOPSLA},
  pages     = {1--26},
  year      = {2021},
  month     = oct,
  doi       = {10.1145/3485527},
  url       = {https://doi.org/10.1145/3485527},
  eprint    = {2109.01950},
  archiveprefix = {arXiv}
}

@inproceedings{godoy2023frontier,
  author    = {Godoy, William F. and Valero-Lara, Pedro and Anderson, Caira and Lee, Katrina W. and Gainaru, Ana and Ferreira da Silva, Rafael and Vetter, Jeffrey S.},
  title     = {{Julia} as a unifying end-to-end workflow language on the {Frontier} exascale system},
  booktitle = {Proceedings of the SC '23 Workshops of the International Conference on High Performance Computing, Network, Storage, and Analysis},
  pages     = {1989--1999},
  year      = {2023},
  month     = nov,
  doi       = {10.1145/3624062.3624278},
  url       = {https://doi.org/10.1145/3624062.3624278},
  eprint    = {2309.10292},
  archiveprefix = {arXiv}
}

@misc{rizvi2021communication,
  author        = {Rizvi, Amal and Hale, Kyle C.},
  title         = {A Look at Communication-Intensive Performance in {Julia}},
  year          = {2021},
  month         = sep,
  eprint        = {2109.14072},
  archiveprefix = {arXiv},
  howpublished  = {arXiv:2109.14072},
  url           = {https://arxiv.org/abs/2109.14072}
}

@misc{candelaresi2026trixiscaling,
  author        = {Candelaresi, Simon and Geihe, Benedict and Artiano, Marco and Christmann, Lars and Churavy, Valentin and Rueda-Ram{\'i}rez, Andr{\'e}s and Ranocha, Hendrik and Gassner, Gregor J. and Schlottke-Lakemper, Michael},
  title         = {Massively parallel numerical simulations with {Julia}},
  year          = {2026},
  month         = jul,
  eprint        = {2607.25866},
  archiveprefix = {arXiv},
  primaryclass  = {math.NA},
  howpublished  = {arXiv:2607.25866},
  url           = {https://arxiv.org/abs/2607.25866}
}

@article{bishnu2023mpasocean,
  author  = {Bishnu, Siddhartha and Strauss, Robert R. and Petersen, Mark R.},
  title   = {Comparing the Performance of {Julia} on {CPUs} versus {GPUs} and {Julia-MPI} versus {Fortran-MPI}: a case study with {MPAS-Ocean} ({Version} 7.1)},
  journal = {Geoscientific Model Development},
  volume  = {16},
  number  = {19},
  pages   = {5539--5559},
  year    = {2023},
  month   = oct,
  doi     = {10.5194/gmd-16-5539-2023},
  url     = {https://doi.org/10.5194/gmd-16-5539-2023}
}

@inproceedings{willemsen2026autotuning,
  author    = {Willemsen, Floris-Jan and Ringoot, Evelyne and Edelman, Alan},
  title     = {Portable to Efficient: Auto-Tuning Hardware-Agnostic {GPU} Kernels in {Julia}},
  booktitle = {Workshop Proceedings of the 55th International Conference on Parallel Processing},
  pages     = {67--74},
  year      = {2026},
  month     = sep,
  doi       = {10.1145/3816891.3834891},
  url       = {https://doi.org/10.1145/3816891.3834891},
  eprint    = {2608.21227},
  archiveprefix = {arXiv}
}

@misc{churavy2022bridging,
  author        = {Churavy, Valentin and Godoy, William F. and Bauer, Carsten and Ranocha, Hendrik and Schlottke-Lakemper, Michael and R{\"a}ss, Ludovic and Blaschke, Johannes and Giordano, Mos{\`e} and Schnetter, Erik and Omlin, Samuel and Vetter, Jeffrey S. and Edelman, Alan},
  title         = {Bridging {HPC} Communities through the {Julia} Programming Language},
  year          = {2022},
  month         = nov,
  eprint        = {2211.02740},
  archiveprefix = {arXiv},
  primaryclass  = {cs.DC},
  howpublished  = {arXiv:2211.02740},
  url           = {https://arxiv.org/abs/2211.02740}
}

@inproceedings{godoy2023portability,
  author    = {Godoy, William F. and Valero-Lara, Pedro and Dettling, T. Elise and Trefftz, Christian and Jorquera, Ian and Sheehy, Thomas and Miller, Ross G. and Gonzalez-Tallada, Marc and Vetter, Jeffrey S. and Churavy, Valentin},
  title     = {Evaluating performance and portability of high-level programming models: {Julia}, {Python/Numba}, and {Kokkos} on exascale nodes},
  booktitle = {2023 IEEE International Parallel and Distributed Processing Symposium Workshops (IPDPSW)},
  pages     = {373--382},
  year      = {2023},
  month     = may,
  doi       = {10.1109/IPDPSW59300.2023.00068},
  url       = {https://doi.org/10.1109/IPDPSW59300.2023.00068},
  eprint    = {2303.06195},
  archiveprefix = {arXiv}
}

@inproceedings{hunold2020communication,
  author    = {Hunold, Sascha and Steiner, Sebastian},
  title     = {Benchmarking {Julia}'s Communication Performance: Is {Julia} {HPC} ready or Full {HPC}?},
  booktitle = {2020 IEEE/ACM Performance Modeling, Benchmarking and Simulation of High Performance Computer Systems (PMBS)},
  pages     = {20--25},
  year      = {2020},
  month     = nov,
  doi       = {10.1109/PMBS51919.2020.00008},
  url       = {https://doi.org/10.1109/PMBS51919.2020.00008}
}

@inproceedings{lin2021portability,
  author    = {Lin, Wei-Chen and McIntosh-Smith, Simon},
  title     = {Comparing {Julia} to Performance Portable Parallel Programming Models for {HPC}},
  booktitle = {2021 International Workshop on Performance Modeling, Benchmarking and Simulation of High Performance Computer Systems (PMBS)},
  pages     = {94--105},
  year      = {2021},
  month     = nov,
  doi       = {10.1109/PMBS54543.2021.00016},
  url       = {https://doi.org/10.1109/PMBS54543.2021.00016}
}

@article{hpctoolkit,
  author  = {Laksono Adhianto and Sinchan Banerjee and Michael Fagan and
             Mark Krentel and Guoqing Marin and John Mellor-Crummey and
             Nathan R. Tallent},
  title   = {{HPCTOOLKIT}: Tools for Performance Analysis of Optimized
             Parallel Programs},
  journal = {Concurrency and Computation: Practice and Experience},
  volume  = {22},
  number  = {6},
  pages   = {685--701},
  year    = {2010},
  doi     = {10.1002/cpe.1553},
  url     = {https://doi.org/10.1002/cpe.1553}
}

@misc{julia-profile,
  author       = {{Julia Programming Language}},
  title        = {Profiling},
  howpublished = {\url{https://docs.julialang.org/en/v1/stdlib/Profile/}},
  note         = {{Julia} documentation, accessed December 2026}
}

@misc{cuda-jl-profiling,
  author       = {{JuliaGPU Contributors}},
  title        = {Benchmarking and Profiling},
  howpublished = {\url{https://cuda.juliagpu.org/stable/development/profiling/}},
  note         = {{CUDA.jl} documentation, accessed December 2026}
}

@inproceedings{levy2020distributed,
  author    = {Ryan Levy and Edgar Solomonik and Bryan K. Clark},
  title     = {Distributed-Memory {DMRG} via Sparse and Dense Parallel Tensor
               Contractions},
  booktitle = {Proceedings of the International Conference for High Performance
               Computing, Networking, Storage and Analysis},
  pages     = {319--332},
  year      = {2020},
  doi       = {10.1109/SC41405.2020.00028},
  url       = {https://doi.org/10.1109/SC41405.2020.00028}
}

@article{besard2019juliagpu,
  author  = {Tim Besard and Christophe Foket and {De Sutter}, Bj{\"o}rn},
  title   = {Effective Extensible Programming: Unleashing {Julia} on {GPUs}},
  journal = {IEEE Transactions on Parallel and Distributed Systems},
  volume  = {30},
  number  = {4},
  pages   = {827--841},
  year    = {2019},
  doi     = {10.1109/TPDS.2018.2872064},
  url     = {https://doi.org/10.1109/TPDS.2018.2872064}
}

@article{besard2019gpuarrays,
  author  = {Tim Besard and Valentin Churavy and Alan Edelman and {De Sutter}, Bj{\"o}rn},
  title   = {Rapid Software Prototyping for Heterogeneous and Distributed Platforms},
  journal = {Advances in Engineering Software},
  volume  = {132},
  pages   = {29--46},
  year    = {2019},
  doi     = {10.1016/j.advengsoft.2019.02.002},
  url     = {https://doi.org/10.1016/j.advengsoft.2019.02.002}
}

@misc{amdgpujl,
  author       = {Julian Samaroo and Anton Smirnov and Ludovic R{\"a}ss and Valentin Churavy and Tim Besard and others},
  title        = {{AMDGPU.jl}: {AMD} {GPU} ({ROCm}) programming in {Julia}},
  howpublished = {\url{https://github.com/JuliaGPU/AMDGPU.jl}}
}

@misc{nvidia_cupti,
  author       = {{NVIDIA Corporation}},
  title        = {{CUPTI}: {CUDA Profiling Tools Interface}},
  howpublished = {\url{https://docs.nvidia.com/cupti/}}
}

@misc{amd_rocprofiler_sdk,
  author       = {{Advanced Micro Devices, Inc.}},
  title        = {{ROCprofiler-SDK} Documentation},
  howpublished = {\url{https://rocm.docs.amd.com/projects/rocprofiler-sdk/en/latest/}}
}

@misc{timeroutputsjl,
  author       = {Kristoffer Carlsson},
  title        = {{TimerOutputs.jl}: Formatted output of timed sections in {Julia}},
  howpublished = {\url{https://github.com/KristofferC/TimerOutputs.jl}}
}

@misc{perfetto,
  author       = {{Google LLC}},
  title        = {{Perfetto}: System profiling, app tracing and trace analysis},
  howpublished = {\url{https://perfetto.dev}}
}

@misc{libblastrampoline,
  author       = {{JuliaLinearAlgebra}},
  title        = {{libblastrampoline}: Using {PLT} trampolines to provide a {BLAS} and {LAPACK} demuxing library},
  howpublished = {\url{https://github.com/JuliaLinearAlgebra/libblastrampoline}}
}

@misc{llvmjl,
  author       = {{JuliaLLVM}},
  title        = {{LLVM.jl}: A {Julia} wrapper for the {LLVM} {C} {API}},
  howpublished = {\url{https://github.com/JuliaLLVM/LLVM.jl}}
}

@misc{krylovkitjl,
  author       = {Jutho Haegeman},
  title        = {{KrylovKit.jl}: {Krylov}-based algorithms for linear problems and eigenvalue problems in {Julia}},
  howpublished = {\url{https://github.com/Jutho/KrylovKit.jl}}
}

@misc{extrae,
  author       = {{Barcelona Supercomputing Center}},
  title        = {{Extrae}: Performance Analysis Instrumentation Package},
  howpublished = {\url{https://tools.bsc.es/extrae}}
}

@misc{blomquist2026subspaceenrichmentdistributedmemoryrealspace,
      title={{Subspace Enrichment for Distributed-Memory Real-Space Parallel DMRG}}, 
      author={Matthew Blomquist and Gregor Dai{\ss} and Alec Dektor and Elijah Pelofske and Philip Fackler and William Godoy and Abhijith Jayakumar and Katherine Klymko and Neil Mehta and Pedro Valero-Lara and Patrick Diehl and Ermal Rrapaj},
      year={2026},
      eprint={2612.23537},
      archivePrefix={arXiv},
      primaryClass={quant-ph},
      url={https://arxiv.org/abs/2612.23537}, 
}

\end{document}